\def\OPALextended{1}
\documentclass[letterpaper]{article}

\usepackage{aaai2027}
\usepackage[hyphens]{url}
\usepackage{graphicx}
\usepackage{natbib}
\usepackage{caption}
\usepackage{algorithm}
\usepackage{algorithmic}
\usepackage{amsmath,amssymb,amsthm}
\usepackage{mathtools}  
\usepackage{textcomp}
\usepackage{paralist}
\usepackage{eurosym}
\usepackage{soul}
\usepackage[list=true]{subcaption}
\usepackage{arydshln}
\usepackage{multirow}
\usepackage{siunitx}
\usepackage{adjustbox}
\usepackage{array}
\usepackage{diagbox}
\usepackage{tikz}
\usetikzlibrary{arrows.meta,positioning,calc,fit,backgrounds,shapes.geometric,shadows}
\usepackage[capitalize]{cleveref}
\crefname{appendix}{appendix}{appendices}
\Crefname{appendix}{Appendix}{Appendices}
\usepackage{xspace}
\usepackage{enumitem}

\usepackage{booktabs}
\usepackage{longtable} 
\newcommand{\OPAL}{\textsc{Opal}\xspace}
\providecommand{\msd}[2]{\ensuremath{#1_{\pm#2}}}
\newcommand{\OpalProverMs}{13.8}

\newcommand{\OpalVerifierMs}{2.2}

\newcommand{\OpalProofBytes}{3456}

\newcommand{\GrothProverMs}{2.4}

\newcommand{\GrothVerifierMs}{1.1}

\newcommand{\GrothProofBytes}{192}

\newcommand{\ZkAucMsd}{\msd{0.514}{0.042}}
\newcommand{\FhAucMsd}{\msd{0.447}{0.061}}

\newcommand{\FF}{\mathbb{F}}
\newcommand{\EE}{\mathbb{E}}
\newcommand{\GG}{\mathbb{G}}
\newcommand{\NN}{\mathbb{N}}
\newcommand{\RR}{\mathbb{R}}
\newcommand{\PP}{\mathrm{Pr}}

\newcommand{\Ext}{\mathsf{Ext}}
\newcommand{\Sim}{\mathsf{Sim}}
\newcommand{\Rfh}{\mathcal{R}_{\mathrm{FH}}}
\newcommand{\srs}{\mathsf{srs}}

\newcommand{\ctx}{\mathsf{ctx}}
\newcommand{\stmt}{\mathsf{stmt}}
\newcommand{\wit}{\mathsf{wit}}

\newcommand{\Eprocess}{e\text{-process}\xspace}
\newcommand{\Cm}{\mathsf{cm}}
\newcommand{\ACm}{A_{\Cm}}
\newcommand{\BCm}{B_{\Cm}}
\newcommand{\WCm}{W_{\Cm}}
\newcommand{\MCm}{M_{\Cm}}

\newtheorem{theorem}{Theorem}
\newtheorem{lemma}{Lemma}
\newtheorem{corollary}{Corollary}
\newtheorem{definition}{Definition}
\newtheorem{proposition}{Proposition}
\theoremstyle{remark}

\theoremstyle{plain}

\providecommand{\todo}[1]{\textit{TODO}}

\usepackage{newfloat}
\usepackage{listings}
\DeclareCaptionStyle{ruled}{labelfont=normalfont,labelsep=colon,strut=off} 
\floatstyle{ruled}
\newfloat{listing}{tb}{lst}{}
\floatname{listing}{Listing}
\newcounter{checksubsection}
\newcounter{checkitem}[checksubsection]

\newcommand{\checksubsection}[1]{%
  \refstepcounter{checksubsection}%
  \paragraph{\arabic{checksubsection}. #1}%
  \setcounter{checkitem}{0}%
}

\newcommand{\checkitem}{%
  \refstepcounter{checkitem}%
  \item[\arabic{checksubsection}.\arabic{checkitem}.]%
}
\newcommand{\question}[2]{\normalcolor\checkitem #1 #2 \color{blue}}
\newcommand{\ifyespoints}[1]{\makebox[0pt][l]{\hspace{-15pt}\normalcolor #1}}

\title{Hide It All, Prove It Anyway: \OPAL{}, a Function-Hiding, Anytime-Valid Zero-Knowledge Proof of Model Ownership}

\author {
    Redwanul Karim\textsuperscript{\rm 1,3},
    Tobias Feigl\textsuperscript{\rm 1,3},
    Christopher Mutschler\textsuperscript{\rm 1,2},
    Felix Ott\textsuperscript{\rm 1},
}
\affiliations {
    \textsuperscript{\rm 1}Fraunhofer Institute for Integrated Circuits IIS, 90411 Nürnberg, Germany\\
    \textsuperscript{\rm 2}Machine Learning and Positioning Systems Department, University of Technology Nuremberg (UTN), 90461 Nürnberg\\
    \textsuperscript{\rm 3}Department of Computer Science, Friedrich-Alexander-Universität Erlangen-Nürnberg (FAU), 91058 Erlangen, Germany\\
    \{redwanul.karim, tobias.feigl, christopher.mutschler, felix.ott\}@iis.fraunhofer.de
}

\ifdefined\OPALextended\else
\fi

\begin{document}

\maketitle

\begin{abstract}
Neural-watermark verification must validate a decision while keeping credentials and detector parameters private. With data-dependent stopping, the false-positive bound must hold whenever testing stops. We present \OPAL{}, a protocol that makes this sequential decision publicly auditable. A common affine score interface connects four watermark families to a registered anytime-valid test. One zero-knowledge proof binds private scores, predictable bets, and the stopping decision to the registered detector. Under the declared conditional null, the test controls false positives at level $\alpha$ despite data-dependent stopping. We prove the same guarantee for the implemented downward-rounded integer capital. A specialized function-hiding construction links polynomial evaluation and arithmetic proofs through shared commitments, with a joint simulation and extraction argument. On twelve keyed CIFAR-10 heads, all 1,152 readouts agree between the native and common representations. All 24 conversion certificates and 72 online proofs verify. Complete implementations using polynomial commitments and Groth16 quantify the costs of two realizations of the registered sequential task. \OPAL{} connects neural-model evidence, statistical validity, and private computation in one verifiable watermark claim.
\end{abstract}

\begin{links}
    \link{Code}{https://github.com/night-fury-me/opal-zkp}
\end{links}

\section{Introduction}
\label{label_introduction}

A trained neural network embodies costly computation \citep{sevilla2022compute} and faces model-extraction threats \citep{tramer2016stealing}. Watermarks embedded in weights, activations, second moments, or trigger responses can supply provenance evidence \citep{uchida2017embedding,adi2018turning,darvish2019deepsigns,karim2026stealknowledgeinheritmark}. Verification must make that evidence independently auditable without compromising the mark.

Disclosing the key $W$ can enable a counter-claim, while revealing the test functional $g$ gives removal optimizers a target~\citep{lukas2023optimization}. The detector algorithm is public, but its projection directions and target patterns are private. Zero-knowledge (ZK) verification protects those secrets. Statistical validity is a separate obligation: if testing stops when the evidence appears favorable, the decision rule must preserve its false-positive bound under that choice.

\begin{figure}[b!]
\centering
\includegraphics[width=\columnwidth]{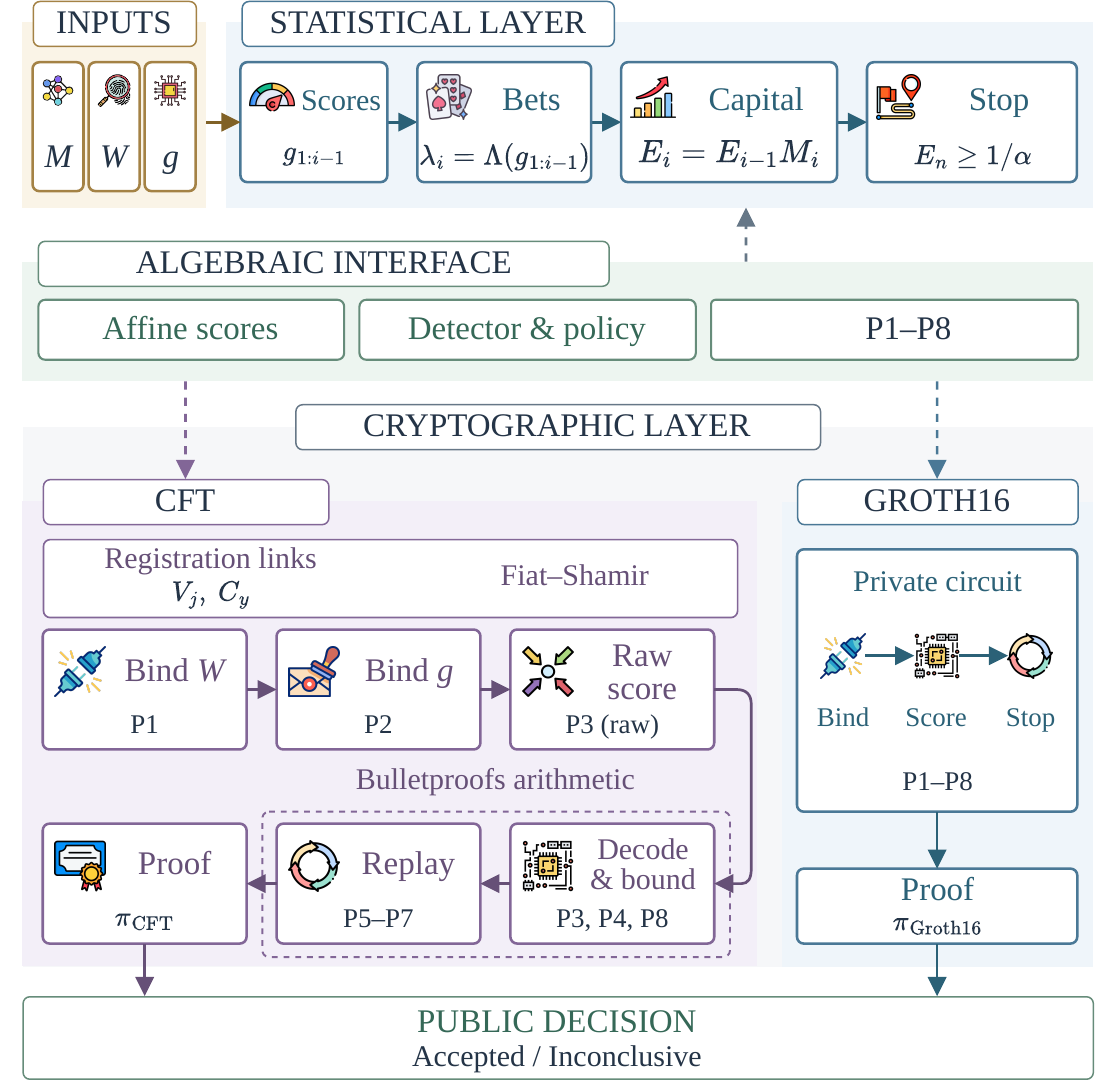}
\caption{CFT and Groth16 independently realize \OPAL{}'s registered task, enforcing (P1)--(P8). The statistical layer shows the theoretical e-process. Both proofs enforce integer replay.}
\label{fig:opal-architecture}
\end{figure}

\OPAL{} certifies private detector evaluation and data-dependent stopping through a common interface (\Cref{label_related_work}). The owner registers the detector and policy before the verifier binds the model and issues probes. A proof binds the hidden scores and bets to the declared stopping decision. Proof backends enforce this registered relation.

An affine score interface connects two verification layers (\Cref{fig:opal-architecture}). It represents each detector over model features recomputed by the verifier. The \emph{statistical layer} accumulates an e-process \citep{ramdas2023game} whose false-positive bound $\alpha$ holds under the conditional null despite data-dependent stopping \citep{ville1939etude}. The \emph{cryptographic layer} certifies private evaluation, betting, and capital updates in one non-interactive zero-knowledge proof (NIZK). Registration certificates bind native detector parameters to the common representation.

We implement the registered decision through specialized function-hiding composition and a private Groth16 circuit. The former links polynomial evaluation to arithmetic proofs. The latter enforces the decision in one circuit with lower measured online costs. Both hide detector coefficients and reuse setup across keys within their supported relation.

\paragraph{Contributions.}
\textbf{C1 (auditable sequential decisions).} We bind registered private scores, predictable bets, and exact capital updates to a stopping decision whose conditional false-positive bound survives integer rounding (\Cref{thm:soundness-statistical}).
\textbf{C2 (native detector interface).} We construct certified mappings for four watermark families into a common online interface, preserving their native readouts and decision rules (Appendix~\ref{app:review-evidence}).
\textbf{C3 (function-hiding composition).} We connect polynomial coefficient proofs to an arithmetic argument through shared commitments and establish joint extraction and simulation for the fixed registered statement (\Cref{thm:soundness-cryptographic,thm:zk-fh}).

On twelve keyed heads sharing one frozen ResNet-18, all 1,152 readouts agree and all 24 conversion certificates and 72 online proofs verify. Complete-protocol experiments measure both realizations (\Cref{sec:exp-pareto}, Table~\ref{tab:headline}B). Fresh owner approvals bind the evidence to the current dispute (\Cref{thm:threshold}).

\section{Related Work}
\label{label_related_work}

\paragraph{\textit{The four watermarking paradigms.}}
We consider four watermark families~\citep{uchida2017embedding,adi2018turning,darvish2019deepsigns,karim2026stealknowledgeinheritmark}, each defining a distinct test functional $g$. Their private keys select tests over layer parameters~\citep{uchida2017embedding}, activation statistics~\citep{darvish2019deepsigns}, or black-box trigger responses~\citep{adi2018turning}. After the specified feature extraction, their private readouts admit a common affine representation (\Cref{label_threat_model}). \OPAL{} certifies its agreement with each native detector and uses it through a common online interface (\Cref{label_methodology}).

\paragraph{\textit{Dedicated private watermark verifiers.}}
\textsc{ZkRoWnn}~\citep{hosseini2023zkrownn} establishes private centralized verification. \textsc{FedZkp}~\citep{yang2024fedzkp} addresses federated models, embedding as in \textsc{FedIPR}~\citep{li2022fedipr} and proving with an $\mathrm{xLPN}$ $\Sigma$-protocol. \textsc{VOW}~\citep{luan2026vow} uses two-party computation (2PC), while \textsc{PK-Judge}~\citep{kanakri2025pkjudge} takes a non-ZK public-key route. \OPAL{} certifies a registered anytime-valid decision across native detectors. Family-specific conversion proofs connect them to this common interface.

\paragraph{\textit{General-purpose proof systems and zkML.}}
General-purpose proof systems also support zero-knowledge machine learning (zkML). \textsc{zkCNN}~\citep{liu2021zkcnn} uses sumcheck for convolutional networks, and \textsc{EZKL}~\citep{ezkl} compiles graphs to \textsc{Halo2}~\citep{halo2}. A fixed circuit can hide detector coefficients and prove a first crossing within a horizon. \OPAL{} defines the registered statistical relation that such a circuit must enforce. The verifier recomputes public features, and the proof certifies private scoring and the stopping decision. We measure this work separately from full inference.

\paragraph{\textit{Detector privacy and function-hiding commitments.}}
Removal optimizers exploit exposed detector information~\citep{lukas2023optimization}, and detector-recovery attacks reconstruct the watermark detector from verifier interactions or black-box access~\citep{jovanovic2024watermark,reynolds2025breaking}. Function-hiding functional commitments support verification without revealing detector parameters~\citep{decastro2023functional,boneh2021functional}. \OPAL{}'s specialized construction is a rank-$r$ function-hiding extension of the Catalano--Fiore--Tucker (CFT) quadratic functional commitment~\citep{catalano2022additive} (\Cref{label_methodology}).

\paragraph{\textit{Classical antecedents.}}
Zero-knowledge watermark proofs predate deep learning~\citep{adelsbach2001zeroknowledge,lichang2006zk}. These works establish private evidence for declared detection predicates. Our setting additionally binds private detector parameters and a data-dependent stopping decision to a registered sequential policy.

\paragraph{\textit{Beyond zero-knowledge.}}
Other verification routes trade trust or interaction. A trusted third party can certify detection~\citep{adelsbach2003watermarking}, while Intel SGX~\citep{costan2016sgx} or TDX~\citep{intel2021tdx} places trust in hardware. SGX faces transient-execution~\citep{vanbulck2018foreshadow} and rollback~\citep{matetic2017rote} attacks. Two-party computation~\citep{yao1986generate} protects private inputs through interaction. \OPAL{} targets a non-interactive, publicly verifiable proof, with identity and chronology supplied by registration.

\paragraph{\textit{Positioning.}}
\OPAL{} contributes a sequential proof relation, certified native mappings, and function-hiding composition for private watermark verification. \Cref{label_threat_model} states its statistical and trust assumptions.

\section{Preliminaries and Threat Model}
\label{label_threat_model}

\subsection{Notation and Watermark Interface}

Both parties hold the same fixed neural network $M : \mathcal{X} \to \mathcal{Y}$ in white-box form at dispute time. Following the $(\mathsf{KeyGen}, \mathsf{Mark}, \mathsf{Verify})$ interface of \citet{adi2018turning}, a \emph{watermark scheme} draws a secret key $W \in \FF_q^d$. Here $d$ is the dimension of the probed layer's parameters~\citep{uchida2017embedding} or activations~\citep{darvish2019deepsigns}, and $\FF_q$ is the pairing curve's scalar field ($q \approx 2^{255}$). The key defines a per-probe test functional $g(M, W, x) \in [a, b]$. Calibration fits a null mean $\mu_0 \in (a, b)$ on a reference class $\mathcal{R}$ of unwatermarked models. After registration and model binding, the verifier issues probes $(x_i)$ that produce scores $g_i := g(M, W, x_i)$. The four schemes of \Cref{label_related_work} share one algebraic form,
\begin{equation}
  y(M, W, x) = \langle W, Q\phi_\ell(M, x)\rangle + \langle b_{\mathrm{lin}}, \phi_\ell(M, x)\rangle + c_{\mathrm{const}},
  \label{eq:functional}
\end{equation}
where $\phi_\ell(M,x)$ contains public model weights, activation means, second moments, or prediction indicators. The registered decoder converts the raw score $y$ to bounded evidence $g$. Writing $a=Q^\top W+b_{\mathrm{lin}}$ gives the common affine form. Compilation proofs bind $a$ to native keys: projection rows for Uchida/DeepSigns, $\operatorname{vec}(VDV^\top)$ for TwinMark SM-Feat, and private selectors over Adi's public argmax pool. Their exact mappings and native decisions appear in Appendix~\ref{app:review-evidence}.

Verification turns the scores into evidence through the e-process~\citep{ramdas2023game}
\begin{equation}
  E_n \;=\; \prod_{i=1}^{n} \bigl(1 + \lambda_i\,(g_i - \mu_0)\bigr), \qquad E_0 := 1,
  \label{eq:eprocess}
\end{equation}
The null is $H_0:\EE[g_i\mid\mathcal F_{i-1}]\le\mu_0$ at every step.
Here $E_n$ is the wealth of a gambler who stakes a fraction $\lambda_i$ on each score exceeding $\mu_0$, so growth in $E_n$ is evidence against the declared null. Each bet $\lambda_i \in [0, \lambda_{\max}]$, with $\lambda_{\max} := 1/(\mu_0 - a)$, is \emph{predictable}: it depends only on the earlier scores $(g_1,\dots,g_{i-1})$. Predictability keeps $E_n$ a test supermartingale under the null, so Ville's inequality~\citep{ville1939etude} permits stopping at the first $E_n\ge1/\alpha$, or returning inconclusive at $n_{\max}$, without inflating the conditional Type-I level $\alpha$. The proof certifies this rule on the hidden scores. We write $C_W$ for the registered credential commitment and use Pedersen commitments~\citep{pedersen1991noninteractive} to link shared witnesses in the specialized construction. The symbol $\pi$ denotes the bundled NIZK proof.

\subsection{Threat Model}

\OPAL{} must protect two secrets at once. Disclosing the key $W$ opens \emph{ambiguity} attacks, in which a second party manufactures a counter-claim of ownership~\citep{fan2019passport,kapusta2021survey}. 
Disclosing the functional $g$ enables targeted \emph{removal} by revealing the attacker's optimization objective~\citep{lukas2023optimization,jovanovic2024watermark,reynolds2025breaking}. The proof must therefore conceal both the credential and the detector parameters. 
A sequential protocol must certify how the probe count $n$ depends on the evidence. Building on private verification~\citep{hosseini2023zkrownn,yang2024fedzkp,luan2026vow}, \OPAL{} binds that decision to the e-process of \Cref{eq:eprocess}. A declared maximum horizon bounds the computation, while the certified stopping index can vary with the scores.

\OPAL{} serves two trust topologies over one verifier interface: \emph{single-owner}, where one party holds $W$, and \emph{$t$-of-$n$}, where the key is shared so no coalition smaller than $t$ can reconstruct it. The threshold case composes with the single-owner protocol rather than replacing it.

\subsection{Problem Statement and Scope}

Four assumptions hold throughout. \emph{(A1) Model access.} Both parties hold the same fixed parameters of $M$ at dispute time, by court order or consortium agreement. The verifier authenticates the model and recomputes its registered features. Black-box settings and hiding $M$ itself are out of scope. \emph{(A2) Calibration.} Under the admitted null, $\EE[g_i\mid\mathcal F_{i-1}]\le\mu_0$. Population membership alone does not establish this bound. Admission fixes the population, sampling law, and calibration before testing. Unsupported populations receive an inconclusive ownership assessment. A justified admission-failure probability $\delta_{\rm adm}$ adds to the conditional level $\alpha$ (\Cref{app:b2}). \emph{(A3) Adversary.} The prover may deviate arbitrarily. Privacy is against analysis of the verifier's full view, including public stopping outputs. \emph{(A4) Substrate.} The proof uses authenticated parameters whose setup trapdoor is unavailable to the prover. SRS consistency does not establish erasure. A strengthening \emph{(A3$'$)} caps bets at $(1-\delta)\lambda_{\max}$, with $\delta=1/2$ in the completed experiments.

The completed joint argument in \Cref{app:cryptographic} assumes \emph{(X1)} discrete-log hardness, \emph{(X2)} hardness of recovering the trapdoor from the actual published SRS, \emph{(X3)} algebraic adversaries in the AGM~\citep{fuchsbauer2018algebraic}, and \emph{(X4)} domain-separated random oracles~\citep{fiat1986how}, together with a compatible arithmetic argument providing extraction and auxiliary-input zero knowledge. Function-hiding compares views with the same public outputs (\Cref{def:same-accept}). Public features, verdicts, and stopping times remain visible.

Given the public statement $(M, C_W, C_Q, C_b, C_c, \alpha)$, whose $(C_Q, C_b, C_c)$ are function-hiding commitments to the triple of \Cref{eq:functional}, the prover outputs $n \le n_{\max}$, a bit $\mathsf{accept} \in \{0,1\}$, and a proof $\pi$ meeting three obligations. \emph{Completeness} (\Cref{thm:completeness}) ensures verification for a valid trajectory of the declared integer test, whether accepting or inconclusive. \emph{Anytime-valid soundness} (\Cref{thm:soundness-statistical,thm:soundness-cryptographic}) bounds the acceptance probability by $\alpha + \mathsf{negl}(\lambda)$ under the conditional null and prescribed probes, even under data-dependent stopping. Population-admission failures are accounted for separately. \emph{Zero-knowledge} (\Cref{thm:zk-fh}) simulates $\pi$ for the fixed public statement without the detector, credential, or score witness.

Registration supplies claimant identity and priority. A proof establishes correct use of the registered detector, rather than legal ownership by itself. Fingerprinting is out of scope, and removal robustness is inherited from the embedding scheme.

\section{Methodology}
\label{label_methodology}
\label{sec:method}

\OPAL{} binds private evaluation and the sequential decision to a registered
detector and policy (\Cref{fig:opal-architecture}). The verifier authenticates
model features and issues fresh probes. The prover certifies the resulting
hidden scores, bets, and stopping decision. We first define the common
obligations, then the native mappings and CFT composition
(\Cref{alg:opal-protocol}, Appendix~\ref{app:statistical}).

\subsection{Construction}
\label{sec:method-construction}

\paragraph{Statistical layer: e-process with bounded plug-in betting.}
After registration and model binding, the verifier draws probe indices
independently and uniformly with replacement. The prover follows this issued
stream to accumulate the e-process of \Cref{eq:eprocess}. To preserve the
supermartingale property under $H_0$, the $\mathcal{F}_{i-1}$-measurable bet satisfies
$\lambda_i \in \bigl[\,0,\ (1-\delta)\,\lambda_{\max}\,\bigr]$, for the margin
$\delta$ of assumption~(A3$'$). \OPAL{} uses the bounded adaptive plug-in
betting rule
\begin{equation}
  \Lambda(g_1,\dots,g_{i-1})
  \;:=\;
  \mathrm{clip}_{[0,(1-\delta)\lambda_{\max}]}\!
  \Bigl(\tfrac{(\hat{\mu}_{i-1} - \mu_0)^+}{\widehat{\mathrm{Var}}_{i-1}^+}\Bigr),
  \label{eq:plugin-grow}
\end{equation}
with burn-in-regularized running mean $\hat{\mu}$ and variance
$\widehat{\mathrm{Var}}$. Because $\Lambda$ is a public deterministic function of
the history, the arithmetic proof checks each bet against the committed
scores $g_i$. The
ideal test accepts at the first $E_n\ge1/\alpha$. The implemented test
instead uses the downward-rounded integer capital defined below:
$\mathsf{accept\_bit}=1$ at the first $W_n\ge T$, and $0$ if the horizon
is reached without crossing. Both rules preserve conditional Type-I
control (\Cref{thm:soundness-statistical}). Their stopping indices can differ.

\paragraph{Cryptographic layer: a single NIZK over $\mathcal{R}_{\mathrm{FH}}$.}
A dispute's public statement is
$\mathrm{stmt} = \bigl(C_W,\, C_Q,\, C_b,\, C_c,\, M_{\mathrm{id}},\, n,\,
\mathsf{accept\_bit}\bigr)$, where $M_{\mathrm{id}}$ hashes the model under test,
$n$ is the adaptively chosen probe count, and the commitments are those of
\Cref{label_threat_model}, with the function-hiding construction developed below.
The witness $\mathrm{wit}$ holds $W$, $(Q, b_{\mathrm{lin}}, c_{\mathrm{const}})$,
the scores $g_i$, bets $\lambda_i$, factors $M_i := 1 + \lambda_i(g_i - \mu_0)$,
and their openings against the committed quantities. The relation
$\mathcal{R}_{\mathrm{FH}} \subset \mathrm{stmt} \times \mathrm{wit}$ enforces
the following predicates:
\begin{enumerate}[label=(P\arabic*), leftmargin=*]
  \item Binding of $W$ to its registered commitment $C_W$.
  \item Function-hiding binding of $(Q, b_{\mathrm{lin}}, c_{\mathrm{const}})$
        to $(C_Q, C_b, C_c)$.
  \item Per-probe consistency: the raw projection follows \Cref{eq:functional}
        and the registered decoder yields $g_i$, using verifier-recomputed
        $\phi_\ell(M,x_i)$.
  \item Range certificates $g_i \in [a, b]$, aggregated over $i \in [n]$.
  \item Registered-policy enforcement:
        $\lambda_i = \Lambda(g_1,\dots,g_{i-1})$ via in-circuit replay of the
        declared predictable betting rule.
  \item Exact capital division $W_{i-1}f_i=D U_i+r_i$, with
        $0\le r_i<D$, for the represented factor $f_i/D$.
  \item First crossing of threshold $T$, with capital frozen after stopping,
        or an inconclusive outcome at the declared horizon.
  \item Credential bitness, squared-norm caps, and integer ranges excluding
        field wraparound.
\end{enumerate}
(P5) ensures that each bet depends only on past scores.
In the complete clipped-score implementation,
$W_0=2^{32}$, $T=2^{72}$, and $n_{\max}=512$.
Signed projections are floor-divided and clipped to $[-1/2,1/2]$.
Each update rounds capital downward and caps it at $T$.
The native/common study uses hit/miss factors $9/8$ and $5/8$ and freezes
the actual crossing capital. Appendix~\ref{app:b3} specifies both policies.

\paragraph{Certified native mappings.}
The common score interface preserves projection decoding for Uchida/DeepSigns,
TwinMark's rank-16 SM-Feat vote-or-matched rule, and Adi's exact argmax hits.
Adi hides 32 selected indices and targets within a public 64-image pool.
Registration certificates bind native parameters to common coefficients,
preserving native readouts and predicates. Sequential acceptance additionally
requires the e-process to cross its threshold
(Appendix~\ref{app:review-evidence}).

\paragraph{Specialized function-hiding construction.}
The CFT realization links private polynomial evaluation to the remaining
predicates. The CFT quadratic functional
commitment~\citep{catalano2022additive} binds a quadratic form but is not
function-hiding. Our rank-$r$ extension makes it hiding through a KZG-mul-coeff (Kate--Zaverucha--Goldberg multiplication-coefficient)
inner-product argument (\Cref{app:kzg-mul-coeff}): the functional matrix
$Q = \sum_{k=1}^{r} a_k b_k^{\top}$ is committed by its factors under the KZG
basis, and each per-probe value $y = a^{\top} w$ is certified as the coefficient
of $X^{d-1}$ in the product $a_{\mathrm{rev}}(X)\,w(X)$, pinned to the genuine
coefficient by a degree-and-divisibility sub-proof. A paired blinding row
$\{[\alpha^i h]_1\}$ and fresh full-field masks hide factor evaluations and
the product split. Shared Pedersen commitments link their coefficients and
scores to the arithmetic argument. The joint simulator in
\Cref{app:cryptographic} preserves the registered public statement. 
This construction builds directly on CFT pairing
algebra~\citep{libert2016functional,weewu2024succinct}. Earlier function-hiding
functional commitments reach the property from outside that line, over
lattices~\citep{decastro2023functional} or through general-purpose
proof machinery~\citep{boneh2021functional}.
\Cref{thm:zk-fh} states the joint hiding guarantee, and
\Cref{app:kzg-mul-coeff} gives the coefficient construction.

\paragraph{Bridge to the committed key.}
A function-hiding commitment to $g$ must refer to the same credential as
$C_W$. For each registered coefficient, the polynomial link and arithmetic
proof share $V_j=a_jG+r_jH$. They likewise share each raw-score commitment
$C_y=yG+r_yH$. The registration link extracts common coefficients, the
KZG checks fix the score, and Pedersen binding joins it to the arithmetic
witness. A fresh proof transcript binds these components and the session
context (\Cref{app:b4}).

\paragraph{Bounds enforcement and aggregation.}
A compatible Bulletproofs arithmetic argument~\citep{bunz2018bulletproofs}
enforces the ranges, strategy, integer capital, and first crossing over these
shared commitments. The joint argument uses domain-separated transcripts
and the arithmetic component's extraction and auxiliary-input zero knowledge.

\paragraph{Two realizations of the registered decision.}
The KZG score core uses univariate polynomial operations and a degree-bounded
SRS reused across registered coefficients. Its component cost is measured
separately from complete arithmetic replay (\Cref{sec:exp-scaling}).
The complete construction publishes the powers needed by its masks and
degree checks and assumes the setup trapdoor remains unknown
(Appendix~\ref{app:kzg-srs}). A private Groth16 circuit enforces the same
numerical policy with in-circuit registration openings and score computation.
It uses different commitments and does not wrap the CFT transcript.
Both realizations hide detector coefficients and reuse setup across keys
within a fixed supported relation.

\paragraph{Multi-owner extension.}
The construction supports threshold custody by reconstructing $W$ from
KZG-checked shares. The authorized combiner learns $W$.
Fresh signatures from $t$ distinct registered owners separately approve the
current model, challenge, and proof. This prevents a previous reconstructor
from authorizing a new dispute alone while owner signing keys remain protected
(\Cref{thm:threshold}, Appendix~\ref{app:refinements}).

\subsection{Theory}
\label{sec:theory}

The guarantees cover the represented statistical test and complete linked
relation. Proofs appear in Appendices~\ref{app:statistical} and~\ref{app:cryptographic}.

\begin{proposition}[Completeness]
\label{thm:completeness}
For bounded registered inputs, an honest witness satisfying (P1)--(P8)
produces a verifying proof of its first-crossing outcome, including an
inconclusive outcome at $n_{\max}$.
\end{proposition}
Exact quotients and remainders determine the integer trajectory.
Completeness guarantees a proof of that trajectory, whether or not a marked
model crosses the threshold. Integer and real-valued stopping indices can differ.

\begin{theorem}[Statistical soundness and anytime validity]
\label{thm:soundness-statistical}
Under $\EE[g_i\mid\mathcal F_{i-1}]\le\mu_0$, the prescribed probe law,
and predictable safe bets, the nonnegative process in \Cref{eq:eprocess}
crosses $1/\alpha$ with probability at most $\alpha$.
The implemented downward-rounded capital crosses $T$ with probability
at most $W_0/T=2^{-40}$ under the corresponding represented null.
\end{theorem}
\begin{proof}
Each active expected factor is at most one. Downward rounding and capping
cannot increase capital, and freezing is stopping. The represented process
is therefore a nonnegative supermartingale, so Ville's inequality applies.
\end{proof}
Population-admission and cryptographic failures contribute separate error
terms. Applying the conditional bound requires a justified null population.

\begin{theorem}[Cryptographic knowledge-soundness]
\label{thm:soundness-cryptographic}
Under (X1)--(X4), commitment binding, and extraction for the compatible
arithmetic argument, an accepting complete CFT proof yields a witness for
the registered (P1)--(P8) relation, except with the composed knowledge error.
\end{theorem}
The extractor joins coefficient, score, and arithmetic openings through
the shared Pedersen commitments. The argument accounts for the actual SRS,
independent auxiliary generators, and multi-round Fiat--Shamir extraction
(\Cref{app:b4}). Component error constants are not transferred to the full proof.

\begin{theorem}[Zero-knowledge and function-hiding]
\label{thm:zk-fh}
Assume the setup and random-oracle conditions above and auxiliary-input
zero knowledge of the compatible arithmetic argument.
For fixed registration and session data, a witness-free simulator produces
the complete linked proof with an indistinguishable distribution.
Function-hiding is conditioned on identical declared public information.
\end{theorem}
Fresh factor and product masks have determinants $z-\tau$ and
$z^d(z-\tau)$ at nonexceptional opening points. Their joint uniformity
lets the simulator preserve registered commitments, simulate KZG and Sigma
messages, then replace the arithmetic proof over those same commitments
(\Cref{app:b5}). Public features, verdicts, and stopping indices remain
visible. Owner signatures belong to the separate authorization functionality.

\section{Results}
\label{label_experiments}

\providecommand{\msd}[2]{\ensuremath{#1_{\pm#2}}}

We evaluate sequential validity, agreement with native detectors, and complete
private verification. Component benchmarks isolate algebraic costs.

\subsection{Experimental Setup}
\label{sec:exp-setup}
We implement \OPAL over the BLS12-381 pairing group. The component study
compares Groth16, Halo2, Plonky2, Spartan, Bulletproofs, ZkRoWnn, and FedZKP,
with zkCNN and EZKL considered separately as full-inference systems.
Baselines use their native curves.
The dimension sweep covers $d=16$ to $1024$ at $n=80$, with ten fixed seeds
and 30 warm repeats. It measures algebraic components. The complete comparison
below measures all (P1)--(P8) checks.

The complete comparison uses $d=128$, 32 credential bits, horizon 512,
and twelve workers on an Intel Core i7-14700K.
Three projection marks are embedded in an ImageNet-pretrained ResNet-18.
The separate four-method study trains twelve keyed CIFAR-10 heads on one
frozen ResNet-18, with three keys per method.
Appendix~\ref{app:review-evidence} gives the native predicates, training
configuration, public extraction, setup, and key-loading costs.

\subsection{Statistical Soundness and Anytime-Valid Power}
\label{sec:exp-stat}
Under the conditional null in \Cref{label_threat_model}, the e-process
controls false crossings under data-dependent stopping
(\Cref{thm:soundness-statistical}).
The synthetic null experiment records 36 acceptances among
100,000 trials across ten seeds at $\alpha=2^{-10}$.
Calibration coverage is a separate question. In the 256-model held-out study,
ten exact means exceed the calibrated bound. All three acceptances occur
among those ten models. The clipped-score study has two mean violations among 192 variants
and no crossings. Zero observed crossings do not certify a $2^{-40}$
population error rate. Admission must justify the conditional-mean bound
for the declared deployment population (\Cref{app:b2}).

\begin{figure}[t]
\centering
\includegraphics[width=0.92\columnwidth]{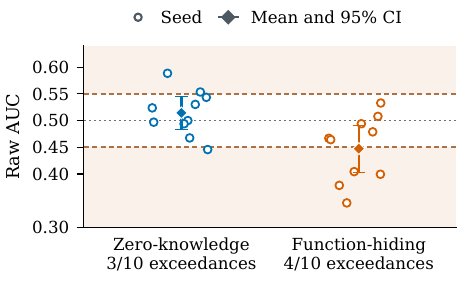}
\caption{Raw distinguisher AUCs over ten seeds for the zero-knowledge and
function-hiding tests. Circles show seeds. Diamonds and bars show means and
95\% $t$-intervals. Shaded tails mark
$\max(\mathrm{AUC},1-\mathrm{AUC})>0.55$. The dotted line marks chance at 0.50.}
\label{fig:hiding}
\end{figure}

\begin{figure*}[t]
\centering
\includegraphics[width=\textwidth]{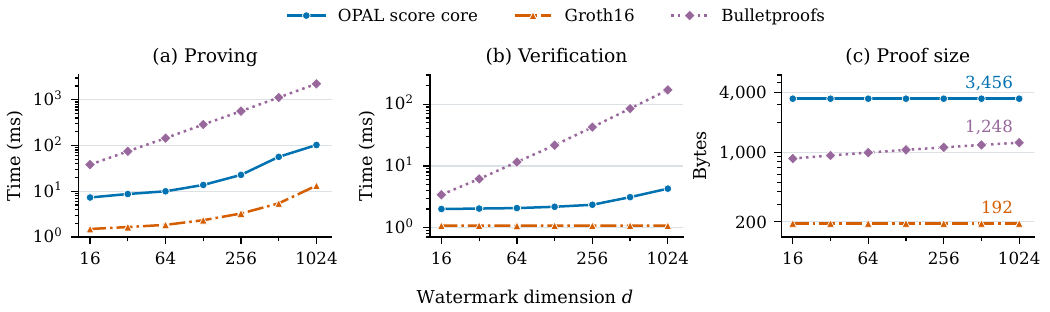}
\caption{Algebraic-component scaling at $n=80$ over ten seeds.
Curves show medians and shading shows interquartile ranges on logarithmic axes.
\OPAL{} denotes the score core. Endpoint labels in panel (c) give proof bytes
at $d=1024$.}
\label{fig:scaling}
\end{figure*}

For the half-cap policy in \Cref{eq:plugin-grow}, we compare adaptive and
fixed bets on the same 4,000 synthetic streams at $\alpha=2^{-40}$.
Table~\ref{tab:stat} reports all four families.
Adaptive bets spend over 99.98\% of active steps at the cap for
Uchida, DeepSigns, and TwinMark-like streams, and 3.52\% for Adi-like streams.
Fixed half-cap betting matches the first three median stopping counts and
stops earlier on the Adi-like streams.
Figure~\ref{fig:power} shows the full-cap stopping diagnostic.
Appendix~\ref{app:review-evidence} gives half-cap score, bet, and capital trajectories.

\begin{table}[t]
\setlength{\tabcolsep}{1mm}
\centering
\caption{Paired synthetic stopping study at $\alpha=2^{-40}$, half-cap
policy, 1,000 streams per family, horizon 2,000. Counts are probes.
Every adaptive and fixed run accepts within the horizon.}
\label{tab:stat}
\small
\begin{tabular}{lrrrr}
\toprule
 & \multicolumn{2}{c}{Adaptive} & \multicolumn{2}{c}{Fixed half-cap}\\
Scheme & Median & p95 & Median & p95\\
\midrule
Uchida & 153 & 158 & 153 & 158\\
Adi & 67 & 99 & 43 & 70\\
DeepSigns & 237 & 245 & 237 & 245\\
TwinMark & 386 & 396 & 386 & 396\\
\bottomrule
\end{tabular}
\end{table}

\subsection{Zero-Knowledge and Function-Hiding}
\label{sec:exp-zk}
A classifier separating honest from re-randomized proofs has mean AUC
\ZkAucMsd, and the functional classifier has AUC \FhAucMsd.
The raw zero-knowledge records contain two of ten values above 0.55.
With orientation $\max(\mathrm{AUC},1-\mathrm{AUC})$, three ZK and four
function-hiding values exceed 0.55 (Figure~\ref{fig:hiding}).
These are implementation diagnostics. The privacy guarantee rests on the
joint fixed-statement simulator of \Cref{thm:zk-fh}, not on classifier accuracy.

\subsection{Native Compatibility and Complete Verification}
\label{sec:exp-pareto}
\paragraph{Four native methods.}
All 1,152 readouts agree between the native and common representations
across 36 model/key cases.
All twelve marked heads pass their native tests and all 24 controls reject.
The common sequential extension accepts 3/3 Uchida, 2/3 DeepSigns,
0/3 TwinMark, and 3/3 Adi cases within 512 probes, with no control crossings.
One DeepSigns control has 25/32 matching bits and falls outside the
sequential null of at most 24/32 despite rejecting the native 26/32 rule.
Preserving native decisions does not guarantee a sequential crossing within the horizon.

Both private native and common paths use Groth16.
Median native/common proving times in seconds are
1.12/1.73 (Uchida), 1.12/1.70 (DeepSigns), 14.12/51.62 (TwinMark),
and 0.38/1.20 (Adi).
All 72 online and 24 conversion proofs verify.
The common algebraic interface connects each native decoder to the same
sequential policy. The implementation uses four family-specific circuits,
each reusable across detector keys. Appendix~\ref{app:review-evidence}
reports their setup inventory and measurement provenance.
Public extraction medians are 25/123/244/129\,ms in the same method order.
Adi's warm 64-image pool inference takes 35.23\,ms versus 15.97\,ms
for the native 32-trigger path.
Test accuracy is 85.68--86.44\%, versus the 85.85\% baseline, on all
10,000 CIFAR-10 test images.

\paragraph{Complete registered decisions.}
Table~\ref{tab:headline} separates component costs from two complete
realizations of \OPAL. Both keep detector coefficients private.
Both implementations agree on five matched cases: marked models cross after
86, 106, and 98 probes, while an unmarked model and a wrong-key claim remain
inconclusive.
A separate CFT session exercises fresh two-of-three owner authorization.
Public re-verification accepts all proofs and rejects altered features,
registration substitutions, and a spliced CFT proof.

The CFT realization combines polynomial score proofs, registration links,
shared scalar commitments, and a Bulletproofs arithmetic argument.
Proof construction averages 140.124\,s. Registration links and scalar commitments
account for 93.7\% of its 720,785-byte payload.
Groth16 enforces the registered numerical task inside one circuit,
using different registration commitments. Its 192-byte proof takes
4.424\,s to construct with parameters loaded.
Complete authorized verification, including model extraction, takes
28.850\,s for the fresh CFT session.
Appendix~\ref{app:review-evidence} reports setup, key loading, public inputs,
signatures, and the proof payload breakdown.

\begin{table*}[t]
\centering
\caption{A: algebraic components at
$d=128,n=80$ (mean$_{\pm\mathrm{std}}$, ten seeds, times in ms).
B: complete private (P1)--(P8) realizations at $d=128,H=512$
(five matched cases, parameters loaded, times in s).
CFT includes registration links, scalar commitments, and Bulletproofs
arithmetic. Proof bytes exclude public inputs, signatures, and setup.
Setup measures local parameter generation, including arithmetic-generator
initialization in B (Appendix~\ref{app:review-evidence}).}
\label{tab:headline}
\small
\begin{tabular}{l r r r c r}
\toprule
\multicolumn{6}{l}{\textbf{A. Algebraic components ($d=128,n=80$)}}\\
 & \multicolumn{2}{c}{\textbf{Time}} & \textbf{Proof} & \multicolumn{2}{c}{\textbf{Setup}} \\
\cmidrule(lr){2-3}\cmidrule(lr){5-6}
System & Prover (ms) & Verifier (ms) & (B) & Kind & (ms) \\
\midrule
Groth16 & \textbf{\msd{2.4}{0.1}} & \msd{1.1}{0.0} & $192$ & circuit & $5.0$ \\
Spartan & \msd{6.2}{0.0} & \msd{2.9}{0.0} & $6{,}512$ & transp. & \textit{n/a} \\
Plonky2 & \msd{7.8}{1.3} & \msd{1.2}{0.0} & $78{,}768$ & transp. & \textit{n/a} \\
Halo2 & \msd{32.0}{0.4} & \msd{1.1}{0.0} & $1{,}504$ & transp. & \textit{n/a} \\
ZkRoWnn & \msd{164.2}{0.7} & \textbf{\msd{0.7}{0.0}} & \textbf{$128$} & trusted & \textit{n/a} \\
Bulletproofs & \msd{291.2}{13.2} & \msd{22.1}{1.4} & $1{,}056$ & transp. & \textit{n/a} \\
FedZKP & \msd{5.4}{0.1} & \msd{4.7}{0.1} & $108{,}843$ & transp. & \textit{n/a} \\
\midrule
\OPAL{} score bundle & \msd{13.8}{0.1} & \msd{2.2}{0.0} & $3{,}456$ & degree-bounded & \msd{2.7}{0.0} \\
\midrule
\multicolumn{6}{l}{\textbf{B. Complete private \OPAL{} realizations ($H=512$)}}\\
Realization & Prover (s) & Verifier (s) & Proof (B) & Setup kind & Setup (s)\\
\midrule
CFT/KZG + links + arithmetic & $140.124$ & $28.685$ & $720{,}785$ & degree-bounded & $39.082$\\
Groth16 circuit & $4.424$ & $0.003879$ & $192$ & circuit & $5.127$\\
\bottomrule
\end{tabular}%

\end{table*}

\subsection{Scaling with Dimension}
\label{sec:exp-scaling}
The score-core sweep in Figure~\ref{fig:scaling} shows constant proof size
over the measured dimensions, slowly growing verification time, and proving time driven by polynomial
operations. Complete realizations incur the cost of the declared circuit
and padding even when the test stops early. Registration links
dominate the specialized realization's payload and are the main target for
reducing communication.

\section{Discussion and Limitations}
\label{label_evaluation}

\providecommand{\msd}[2]{\ensuremath{#1_{\pm#2}}}

\OPAL{} binds native model evidence to a privately proved sequential decision.
The four-method study confirms readout agreement, and the joint security
argument establishes the CFT composition.

\textbf{Protocol and backend costs.}\label{sec:disc-crossover}
Groth16 supplies a succinct realization of the registered decision.
CFT supplies the specialized function-hiding composition.
Both hide detector coefficients and reuse setup within their supported relation.
Registration links dominate the measured CFT payload.
These composition costs differ from the score-core scaling in
Figure~\ref{fig:scaling}. Statistical stopping can reduce the probes required for a decision,
while padded circuits still incur the cost of the full horizon.

\textbf{Calibration is a deployment assumption.}\label{sec:disc-calib}
The conditional theorem requires a justified null population and sampling law.
Reference-class fitting alone does not establish coverage of arbitrary models.
Admission failures are accounted for separately. Without justified admission,
the statistical assessment remains inconclusive even when computation verifies.

\textbf{The cost of multi-owner adjudication.}\label{sec:disc-threshold}\label{sec:exp-threshold}
Threshold custody controls access to the witness, and fresh owner signatures
authorize the current dispute. A combiner reconstructs the witness from
KZG-checked shares and learns it.
For $t=4,N=16,d=128$, 512 selected-share checks take 380.93\,ms and
reconstruction takes 15.35\,$\mu$s.
The tested two-of-three authorization wrapper rejects insufficient approvals
and replay. Distributed private-share proving overhead remains unmeasured
(Appendix~\ref{app:refinements}).

\textbf{Limitations and future work.}\label{sec:disc-limits}\label{sec:disc-future}
The joint proof assumes the setup, AGM/ROM, and arithmetic conditions in
\Cref{app:cryptographic}. Verdicts and stopping times remain public.
Identity and priority depend on registration provenance.
Owners need credential retention or authorized recovery and revocation of
compromised signing keys.
The twelve keyed heads share one frozen encoder. Agreement between native and common readouts
does not guarantee sequential power. Further evaluation should cover broader
populations, removal attacks, and distributed proving. Compact registration
links and faster arithmetic are the main implementation targets for CFT.

\section{Conclusion}
\label{label_conclusion}

\OPAL{} makes private sequential watermark decisions publicly auditable.
Its proof relation binds detector evaluation, predictable betting, and stopping,
while preserving conditional false-positive control under integer arithmetic.
Certified mappings connect four watermark families to one online interface,
with readout agreement verified on trained models. CFT supplies a specialized
function-hiding composition and Groth16 a succinct realization of the decision.
Broader population calibration and lower composition costs remain deployment
priorities.

\section*{LLM Usage Disclosure}
Large language models, including OpenAI Codex, assisted with text editing and
initial experiment code. The authors independently reviewed and tested the code
and take full responsibility for all content. LLMs are not authors and made no
autonomous scientific decisions.

\section*{Acknowledgments}

This work has been carried out within the DARCII project, funding code 50NA2401, sponsored by the German Federal Ministry for Economic Affairs and Climate Action (BMWK), and supported by the German Space Agency at DLR, the Bundesnetzagentur (BNetzA), and the Federal Agency for Cartography and Geodesy (BKG).

\nocite{adelsbach2003watermarking}
\nocite{adelsbach2001zeroknowledge}
\nocite{adi2018turning}
\nocite{attema2022compressed}
\nocite{attema2022fiat}
\nocite{bernhard2012not}
\nocite{bonehgentrywaters2005collusion}
\nocite{boneh2021functional}
\nocite{bowe2019pinocchio}
\nocite{bowe2017powersoftau}
\nocite{vanbulck2018foreshadow}
\nocite{bunz2021proofs}
\nocite{bunz2018bulletproofs}
\nocite{catalano2022additive}
\nocite{cheon2006security}
\nocite{costan2016sgx}
\nocite{darvish2019deepsigns}
\nocite{decastro2023functional}
\nocite{fan2019passport}
\nocite{fiat1986how}
\nocite{fuchsbauer2018algebraic}
\nocite{groth2016size}
\nocite{hoeffding1963probability}
\nocite{howard2020timeuniform}
\nocite{intel2021tdx}
\nocite{jovanovic2024watermark}
\nocite{kanakri2025pkjudge}
\nocite{kapusta2021survey}
\nocite{karim2026stealknowledgeinheritmark}
\nocite{kate2010constant}
\nocite{li2022fedipr}
\nocite{lichang2006zk}
\nocite{libert2016functional}
\nocite{liu2021zkcnn}
\nocite{luan2026vow}
\nocite{lukas2023optimization}
\nocite{matetic2017rote}
\nocite{pedersen1991noninteractive}
\nocite{pointcheval2000security}
\nocite{ramdas2023game}
\nocite{reynolds2025breaking}
\nocite{sevilla2022compute}
\nocite{shafer2019game}
\nocite{hosseini2023zkrownn}
\nocite{tramer2016stealing}
\nocite{uchida2017embedding}
\nocite{ville1939etude}
\nocite{weewu2024succinct}
\nocite{yang2024fedzkp}
\nocite{yao1986generate}
\nocite{halo2}
\nocite{ezkl}

\bibliography{AAAI2027}

\ifdefined\OPALextended
\clearpage
\appendix
\crefalias{section}{appendix}
\crefalias{subsection}{appendix}

\onecolumn
\makeatletter
\def\@tocsec{section}\def\@tocsubsec{subsection}
\renewcommand{\addcontentsline}[3]{%
  \def\@toctype{#2}%
  \ifx\@toctype\@tocsec
    \addtocontents{#1}{\protect\contentsline{#2}{#3}{\thepage}{}}%
  \else\ifx\@toctype\@tocsubsec
    \addtocontents{#1}{\protect\contentsline{#2}{#3}{\thepage}{}}%
  \fi\fi}
\makeatother
\setcounter{tocdepth}{2}
\begingroup
  \par\noindent{\Large\bfseries Appendix}\par
  \vspace{1.0em}
  \par\noindent{\large\bfseries Table of Contents}\par
  \vspace{0.35em}
  \noindent\rule{\linewidth}{0.8pt}\par
  \vspace{0.5em}
  \makeatletter\@starttoc{toc}\makeatother
  \vspace{0.4em}
  \noindent\rule{\linewidth}{0.8pt}\par
\endgroup
\clearpage

\section{Notation}
\label{app:notation}

This section collects the paper's notation and abbreviations. Each symbol is
also defined where it first appears.
The statistical layer uses $\alpha$ for the Type-I level, while Appendix F
uses it for the SRS exponent. $Q$ denotes the functional matrix or,
in Appendix F, a batched-opening quotient. $M$ is the disputed model and
$M_i$ is an e-process factor. Context distinguishes the transcript $\tau$,
stopping time $\tau^\star$, and SRS trapdoor. $K$ counts reference models
or probe slots. $\rho$ denotes a folding challenge or a Pedersen blinder.

{\small

\paragraph{Sets, spaces, fields, and groups.}
\begin{longtable}{@{}p{0.23\linewidth}p{0.70\linewidth}@{}}
\toprule
\textbf{Symbol} & \textbf{Meaning}\\
\midrule
\endfirsthead
\toprule
\textbf{Symbol} & \textbf{Meaning}\\
\midrule
\endhead
\bottomrule
\endlastfoot
$\FF,\ \FF_q$ & Scalar field of the BLS12-381 pairing curve, prime order $q\approx 2^{255}$\\
$q$ & Prime scalar-field order\\
$\FF_q^{\times}$ & Multiplicative group of $\FF_q$\\
$\FF_q[X]$ & Univariate polynomial ring over $\FF_q$\\
$\GG_1,\GG_2,\GG_T$ & Pairing source groups and target group of BLS12-381\\
$\GG$ & A generic cyclic group\\
$\NN,\ \RR$ & Natural numbers, real numbers\\
$\EE,\ \PP$ & Expectation, probability (subscripted by the governing law, e.g.\ $\PP_{H_0}$)\\
$\mathcal{X},\mathcal{Y}$ & Model input and output spaces, $M:\mathcal{X}\to\mathcal{Y}$\\
$\mathcal{R}$ & Reference class of unwatermarked models, $\{M'_1,\dots,M'_K\}$\\
$\mathrm{supp}(\cdot)$ & Support of a distribution or class\\
$[a,b]$ & Public bounded range of the test functional\\
$\mathcal{G}_0$ & Prover's pre-probe $\sigma$-algebra $\sigma(M,W,g)$\\
$\mathcal{F}_i$ & Filtration $\sigma(\mathcal{G}_0,g_1,\dots,g_i)$\\
$\sigma(\cdot)$ & $\sigma$-algebra generated by its arguments\\
$\{0,1\}$ & Bit set (e.g.\ the accept bit)\\
\end{longtable}

\paragraph{Cryptographic objects and commitments.}
\begin{longtable}{@{}p{0.23\linewidth}p{0.70\linewidth}@{}}
\toprule
\textbf{Symbol} & \textbf{Meaning}\\
\midrule
\endfirsthead
\toprule
\textbf{Symbol} & \textbf{Meaning}\\
\midrule
\endhead
\bottomrule
\endlastfoot
$W$ & Secret watermark key, $W\in\FF_q^{d}$\\
$C_W$ & Pedersen commitment to $W$\\
$C_Q,C_b,C_c$ & Function-hiding commitments to the triple $(Q,b_{\mathrm{lin}},c_{\mathrm{const}})$\\
$C_Q^{(k,1)},C_Q^{(k,2)}$ & Per-rank factor-commitment pair for $(a_k,b_k)$\\
$\srs$ & Structured reference string (the authenticated public setup)\\
$\alpha$ (KZG) & Structured-reference-string secret exponent in $\FF_q^{\times}$ (distinct from the Type-I level $\alpha$)\\
$[\cdot]_1,[\cdot]_2$ & Encodings into $\GG_1,\GG_2$; $[\alpha^i]_1$ the SRS monomial powers, $[1]_2$ the $\GG_2$ generator\\
$h,\ H$ & Nothing-up-my-sleeve (NUMS) blinding base and Pedersen base in $\GG_1$\\
$G$ & $\GG_1$ generator used for Pedersen commitments\\
$\{[\alpha^i h]_1\}$ & Paired blinding row of the SRS\\
$\Cm$ & A commitment; $\ACm,\BCm,\WCm,\MCm$ the rank-CFT factor commitments\\
$\rho_a,\rho_b,\rho_y,\rho_t,\rho_w$ & Pedersen blinders (subscript names the committed value)\\
$\pi$ & The bundled NIZK proof\\
$V_j$ & Shared scalar commitment $V_j=a_jG+r_jH$, linking coefficients to arithmetic\\
$\mathsf{KZG}(f)$ & KZG commitment to a polynomial $f$; $\pi_k\in\GG_1$ its opening at index $k$\\
$R_W$ & Norm-cap bound, $\lVert W\rVert^2\le R_W^2$ (predicate (P8))\\
$\{x_i\}$ & Fresh verifier-issued probe stream bound to the session\\
\end{longtable}

\paragraph{Polynomial-commitment notation (\Cref{app:kzg-mul-coeff}).}
\begin{longtable}{@{}p{0.23\linewidth}p{0.70\linewidth}@{}}
\toprule
\textbf{Symbol} & \textbf{Meaning}\\
\midrule
\endfirsthead
\toprule
\textbf{Symbol} & \textbf{Meaning}\\
\midrule
\endhead
\bottomrule
\endlastfoot
$a_{\mathrm{rev}}(X),w(X),c(X)$ & Reversed-coefficient, witness, and product polynomials of the mul-coeff argument\\
$\Sigma(X),\hat F(X)$ & Folded and blinding ($h$-sector) polynomials\\
$w'(X),a'_{\mathrm{rev}}(X)$ & Degree-$d$-blinded variants of $w,a_{\mathrm{rev}}$\\
$v_w,v_a,v_c,v_\Sigma,\hat v$ & Evaluations of the above at the Fiat--Shamir challenge $r$\\
$r$ & Fiat--Shamir evaluation challenge in $\FF_q$\\
$s:=d+2$ & Degree-check shift of the paired blinding row\\
$C_c^{\mathrm{impl}},T_y,C_y$ & Product, score-anchor, and value commitments; $C_y=yG+\rho_y h$\\
$C_{\mathrm{lo}}',C_{\mathrm{hi}}',C_p'$ & Low, high, and product coefficient-binding witness commitments\\
$[c(X)]_{X^{d-1}}$ & Coefficient of $X^{d-1}$ in $c(X)$ (the certified inner-product value)\\
\end{longtable}

\paragraph{Protocol roles, relations, and algorithms.}
\begin{longtable}{@{}p{0.23\linewidth}p{0.70\linewidth}@{}}
\toprule
\textbf{Symbol} & \textbf{Meaning}\\
\midrule
\endfirsthead
\toprule
\textbf{Symbol} & \textbf{Meaning}\\
\midrule
\endhead
\bottomrule
\endlastfoot
$\OPAL$ & The proposed dispute protocol\\
$M,\ M_{\mathrm{id}},\ M'$ & Disputed model; its hash identifier; a reference or alternative model\\
$g(M,W,x)\in[a,b]$ & Per-probe test functional\\
$(Q,b_{\mathrm{lin}},c_{\mathrm{const}})$ & Functional triple: matrix $\in\FF_q^{d\times d}$, linear vector $\in\FF_q^{d}$, constant $\in\FF_q$\\
$\phi_\ell(M,x)$ & Public model-derived weights, activations, moments, or prediction indicators\\
$\Phi$ & Folded public probe feature $\sum_i\rho_\phi^{\,i}\phi_i$\\
$\ell$ & Probed layer index\\
$\mathsf{Sample}$ & Verifier sampling of fresh independent probes after binding\\
$x_i,\ X_i$ & The $i$-th probe (deterministic value / random variable); $X_{k,j}$ a calibration probe\\
$g_i:=g(M,W,x_i)$ & Per-probe score\\
$a_k,b_k$ & Rank-$r$ factor vectors, $Q=\sum_{k=1}^{r}a_k b_k^{\top}$\\
$y=a^{\top}w,\ y_i$ & Raw scalar inner product / affine score of \Cref{eq:functional}; hidden in the complete proof\\
$\Rfh$ & Function-hiding relation, $\Rfh\subset\stmt\times\wit$\\
$\stmt,\ \wit$ & Public statement, private witness\\
$\ctx$ & Context string binding commitments and model identifier\\
$E_n$ & e-process wealth $\prod_{i=1}^{n}(1+\lambda_i(g_i-\mu_0))$, $E_0:=1$\\
$M_i$ & Per-probe e-process factor $1+\lambda_i(g_i-\mu_0)$ (distinct from the model $M$)\\
$B,T,W_i$ & Initial integer capital, acceptance threshold, and represented capital\\
$\Lambda(\cdot)$ & Registered deterministic predictable betting rule\\
$\Pi,\ \Pi_{\Rfh}$ & The OPAL NIZK protocol for $\Rfh$\\
$\mathsf{NIZK.Verify}$ & The (deterministic) verifier algorithm\\
$\mathsf{accept\_bit}\in\{0,1\}$ & Implemented verdict bit, equal to $1$ at the first $W_n\ge T$ and $0$ at the horizon without crossing\\
$P,V,\ \mathcal{P}^{\ast}$ & Prover, verifier, malicious prover\\
$\Ext,\ \Sim$ & Knowledge extractor and witness-free simulator\\
$\mathcal{A},\mathcal{B},\mathcal{D}$ & Adversary, reduction, distinguisher\\
(P1)--(P8) & The eight predicates of $\Rfh$\\
(X1)--(X4) & Cryptographic assumptions, supplemented by arithmetic extraction and zero knowledge (\Cref{app:cryptographic})\\
(A1)--(A4), (A3$'$) & Main-text assumptions and capped-bet strengthening. Appendix B.1 numbers its statistical hypotheses locally\\
(B2.1)--(B2.4) & Calibration hypotheses (\Cref{app:b2})\\
\end{longtable}

\paragraph{Statistical-layer quantities.}
\begin{longtable}{@{}p{0.23\linewidth}p{0.70\linewidth}@{}}
\toprule
\textbf{Symbol} & \textbf{Meaning}\\
\midrule
\endfirsthead
\toprule
\textbf{Symbol} & \textbf{Meaning}\\
\midrule
\endhead
\bottomrule
\endlastfoot
$\lambda_i$ & Predictable bet at probe $i$, $\in[0,\lambda_{\max}]$ (capped at $(1-\delta)\lambda_{\max}$ under (A3$'$))\\
$\lambda_{\max}$ & Betting cap $1/(\mu_0-a)$\\
$\mu_0$ & Null mean, $\mu_0:=\hat\mu_{\max}+\varepsilon_J$\\
$\hat\mu,\ \widehat{\mathrm{Var}}$ & Burn-in-regularized running mean and variance of the scores\\
$\mu_k^{\star},\ \mu^{\star}$ & True per-model null mean; worst case $\max_k\mu_k^{\star}$\\
$\hat\mu_k,\ \hat\mu_{\max}$ & Empirical per-model and maximum calibration mean\\
$\mathsf{P},\ \mathsf{Q}$ & Probe distribution; reference distribution $\mathrm{Unif}(\mathcal{R})$\\
$H_0,\ H_1$ & Null (unwatermarked) and alternative (watermarked) hypotheses\\
$\alpha\in(0,1)$ & Type-I / false-positive level; acceptance threshold $1/\alpha$\\
$\alpha'$ & Calibration failure probability / added false-positive term\\
$\varepsilon_J$ & Calibration slack $(b-a)\sqrt{\log(K/\alpha')/2J}$\\
$\tau^{\star}$ & Theoretical stopping time $\min\{n\le n_{\max}:E_n\ge 1/\alpha\}$\\
$\eta_{\mathrm{B2}}$ & Nontriviality margin, $\mu_0-a\ge\eta_{\mathrm{B2}}$\\
$\mathcal{E}_{\mathrm{cal}}$ & Calibration good event $\{\mu_0\ge\mu^{\star}\}$; $\mathcal{B}_k$ its per-model bad events\\
$J$ & Per-model calibration sample budget\\
\end{longtable}

\paragraph{Parameters and security quantities.}
\begin{longtable}{@{}p{0.23\linewidth}p{0.70\linewidth}@{}}
\toprule
\textbf{Symbol} & \textbf{Meaning}\\
\midrule
\endfirsthead
\toprule
\textbf{Symbol} & \textbf{Meaning}\\
\midrule
\endhead
\bottomrule
\endlastfoot
$\lambda$ & Security parameter ($=128$)\\
$d$ & Probed-layer activation dimension / watermark width (swept $16$--$1024$; operating point $128$)\\
$n$ & Adaptively chosen probe count / stopping time\\
$n_{\max}$ & Probe horizon: 2000 for synthetic diagnostics, 512 for complete runs\\
$r$ & CFT factor rank; the component sweep uses 2, native TwinMark uses 16\\
$K$ & Reference count or probe-bank size, specified by the experiment\\
$t,\ N$ & Required approvals and total owners in a $t$-of-$N$ deployment\\
$S,D$ & Score scale $2^{16}$ and factor denominator $2^{32}$\\
$\delta$ & Bet-cap safety margin $\in(0,1)$ of (A3$'$), set to $1/2$\\
$\rho$ & A folding challenge or subscripted Pedersen blinder\\
$\varepsilon_{\mathrm{crypto}}$ & Composed cryptographic knowledge error\\
$\varepsilon_{\mathrm{bind}},\varepsilon_{\mathrm{ext}}$ & Commitment-binding and extraction errors\\
$L_i$ & Deterministic path-specific capital rounding loss in Appendix B\\
$\varepsilon_{\mathrm{zk}}$ & Complete linked-proof simulation advantage\\
$\varepsilon_{\mathrm{auth}}$ & Failure probability of the registered authorization assumptions\\
\end{longtable}

\paragraph{Operators and notation.}
\begin{longtable}{@{}p{0.23\linewidth}p{0.70\linewidth}@{}}
\toprule
\textbf{Symbol} & \textbf{Meaning}\\
\midrule
\endfirsthead
\toprule
\textbf{Symbol} & \textbf{Meaning}\\
\midrule
\endhead
\bottomrule
\endlastfoot
$\langle\cdot,\cdot\rangle$ & Inner product\\
$(\cdot)^{\top}$ & Vector or matrix transpose\\
$\lVert\cdot\rVert$ & Euclidean norm\\
$\lceil\cdot\rceil$ & Ceiling\\
$\mathrm{clip}_{[0,\cdot]}(\cdot)$ & Clip to the given interval\\
$(\cdot)^{+}$ & Positive part $\max(\cdot,0)$\\
$\mathrm{round}_P(\cdot)$ & Round to $P$-bit fixed point\\
$[n]$ & Index set $\{1,\dots,n\}$\\
$e(\cdot,\cdot)$ & Bilinear pairing $\GG_1\times\GG_2\to\GG_T$\\
$O(\cdot),\Theta(\cdot),\widetilde{O}(\cdot)$ & Asymptotic notation; prover $\widetilde{O}(rd\log d)$, sufficient statistic $O(d)$\\
$x_{\pm y}$ & Mean $\pm$ sample standard deviation (macro $\msd{x}{y}$)\\
$\xleftarrow{\$}\ /\ \stackrel{\mathrm{i.i.d.}}{\sim}$ & Uniform sampling / independent-and-identically-distributed sampling\\
\end{longtable}

\paragraph{Acronyms and abbreviations.}
\begin{longtable}{@{}p{0.23\linewidth}p{0.70\linewidth}@{}}
\toprule
\textbf{Acronym} & \textbf{Expansion}\\
\midrule
\endfirsthead
\toprule
\textbf{Acronym} & \textbf{Expansion}\\
\midrule
\endhead
\bottomrule
\endlastfoot
ZK & Zero-knowledge\\
NIZK & Non-interactive zero-knowledge (proof)\\
FH & Function-hiding\\
SNARK & Succinct non-interactive argument of knowledge\\
IP & Inner product\\
IPA & Inner-product argument\\
KZG & Kate--Zaverucha--Goldberg (polynomial commitment)\\
CFT & Catalano--Fiore--Tucker (functional commitment)\\
SRS & Structured reference string\\
CRS & Common reference string (instantiated here by the SRS)\\
AGM & Algebraic group model\\
ROM & Random oracle model\\
RO & Random oracle\\
PPT & Probabilistic polynomial-time\\
DL, DLOG & Discrete logarithm\\
SZ & Schwartz--Zippel\\
BP & Bulletproofs\\
FS & Fiat--Shamir\\
AUC & Area under the receiver operating characteristic curve\\
ROC & Receiver operating characteristic\\
FPR & False-positive rate\\
MPC & (Secure) multi-party computation\\
2PC & Two-party computation\\
zkML & Zero-knowledge machine learning\\
DKG & Distributed key generation\\
VSS & Verifiable secret sharing\\
TEE & Trusted execution environment\\
SGX, TDX & Intel Software Guard Extensions / Trust Domain Extensions\\
NUMS & Nothing-up-my-sleeve (blinding base)\\
MSM & Multi-scalar multiplication\\
POK & Proof of knowledge\\
R1CS & Rank-1 constraint system\\
ULP & Unit in the last place\\
i.i.d. & Independent and identically distributed\\
BLS12-381 & Barreto--Lynn--Scott pairing curve of embedding degree $12$\\
\end{longtable}

} 

\twocolumn


\section{Proofs of Statistical Soundness}
\label{app:statistical}
\label{app:statistics}

We prove the statistical guarantees of Sections~3--4 for the \OPAL{} dispute protocol (\Cref{alg:opal-protocol}).

\begin{algorithm}[!ht]
\caption{\OPAL{} dispute protocol. The verifier authenticates public model
features and checks a private first-crossing trajectory.}
\label{alg:opal-protocol}
\small
\begin{algorithmic}[1]
\REQUIRE Immutable registration, model digest, policy, horizon $H$
\STATE Bind registration and model; charge the issued-session budget
\STATE Verifier samples fresh independent probes and stores the stream
\STATE $W_0\gets B$; $\mathsf{accept}\gets0$; $n\gets H$
\FOR{$i=1,\ldots,H$}
\STATE Decode the registered score $u_i$ from public features
\STATE Compute the prescribed bet from the preceding scores
\STATE Compute downward-rounded capital using \Cref{app:b3}
\IF{$W_i\ge T$}
\STATE $n\gets i$; $\mathsf{accept}\gets1$; freeze capital; \textbf{break}
\ENDIF
\ENDFOR
\STATE Prove the linked registered (P1)--(P8) relation
\STATE Obtain current owners' signatures on the complete session
\STATE Verifier authenticates the model and recomputes its features
\STATE Check registration, issued probes, proof, and owner approvals
\STATE Atomically consume the session; reject reuse
\RETURN Verified $(n,\mathsf{accept})$
\end{algorithmic}
\end{algorithm}

\subsection{Statistical Soundness via Ville's Inequality}
\label{app:b1}

The e-process $E_n$ controls the Type-I error of the watermark test
uniformly over all stopping rules, including the data-dependent rule that
turns the sequential test into a one-shot proof at the smallest $n$ with
$E_n \ge 1/\alpha$ (\Cref{fig:power}).

\begin{figure}[!ht]
\centering
\includegraphics[width=\columnwidth]{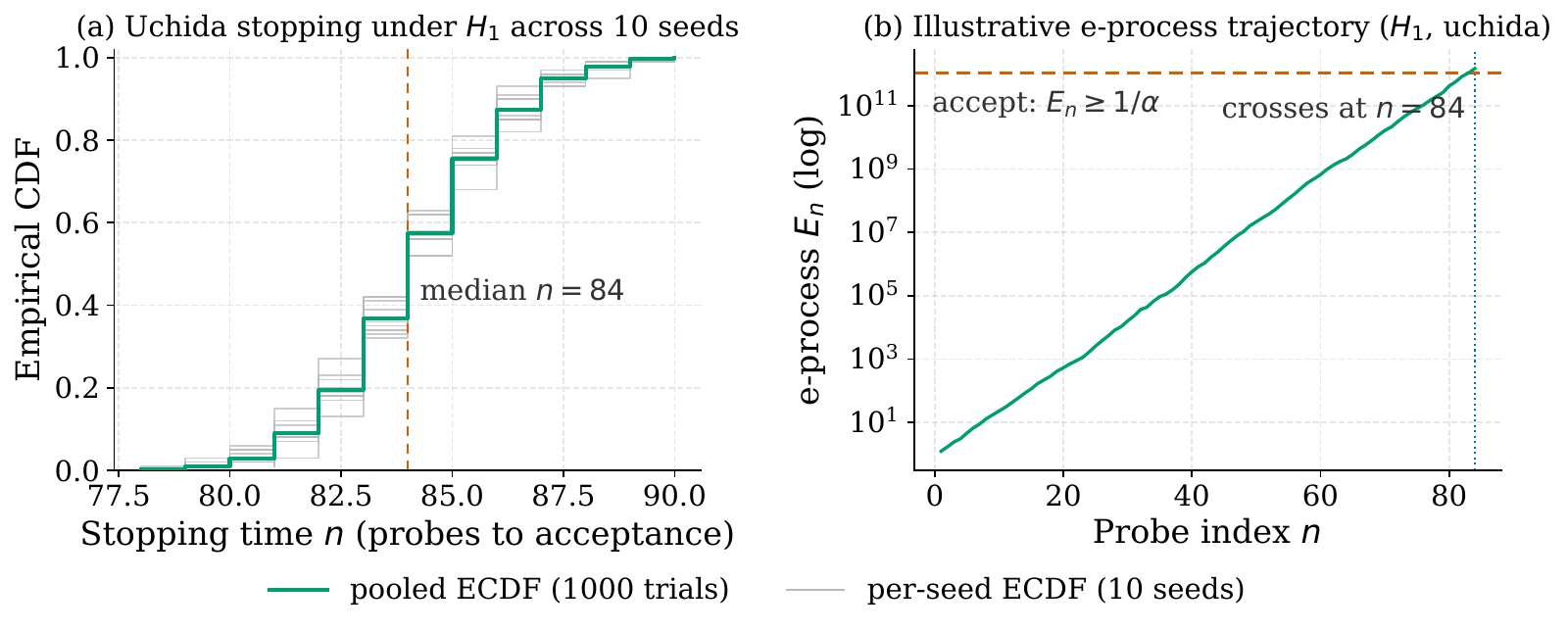}
\caption{Original synthetic full-cap stopping diagnostic on the linear
scheme ($10$ seeds). The \Eprocess crosses the $1/\alpha$ threshold.
The separate half-cap comparison is reported in \Cref{tab:stat}.}
\label{fig:power}
\end{figure}

\paragraph{Filtration.}
Let $\mathcal{G}_0 = \sigma(M, W, g)$ encode the prover's fixed pre-probe
state (committed model, watermark key, test functional, and pre-dispute
randomness). The verifier's fresh probes are independent of this state.
Set $\mathcal{F}_0 := \mathcal{G}_0$ and, for $i \ge 1$,
\[
\mathcal{F}_i \;:=\; \sigma\bigl(\mathcal{G}_0,\, g_1, \dots, g_i\bigr),
\qquad g_j := g(M, W, X_j).
\]
The outputs $\lambda_i := \Lambda(g_1, \dots, g_{i-1})$ are then
$\mathcal{F}_{i-1}$-measurable as compositions of $\Lambda$ with
$\mathcal{F}_{i-1}$-measurable inputs.

\paragraph{E-process.}
Fix a measurable betting strategy
$\Lambda : \bigcup_{i \ge 0} [a,b]^i \to \bigl[0,\, \lambda_{\max}\bigr]$
with cap $\lambda_{\max} := 1/(\mu_0 - a) \in (0, \infty)$, and define
\begin{equation}
\begin{aligned}
\lambda_i &:= \Lambda(g_1, \dots, g_{i-1}), &\qquad
M_i &:= 1 + \lambda_i\,(g_i - \mu_0), \\
E_n &:= \prod_{i=1}^{n} M_i, &\qquad
E_0 &:= 1.
\end{aligned}
\label{eq:b1-eprocess}
\end{equation}

\begin{definition}[Statistical-layer hypotheses]\label{def:b1-hyp}\leavevmode
\begin{enumerate}[label=(A\arabic*),ref=(A\arabic*),leftmargin=*]
\item\label{ass:b1-A1} \emph{Probe distribution.} The probes
$(X_i)_{i \ge 1}$ are independent and identically distributed (i.i.d.)\ from the public distribution $\mathsf{P}$
and independent of the prover's fixed choice of $(M,W,g)$.
The verifier samples fresh draws after registration and model binding,
stores the authoritative stream, and checks its replay in the proof.
Issuance consumes the attempt budget, including abandoned sessions
(\Cref{app:authorization}). A hash of claimant-selected context alone
would not establish this independence.
\item\label{ass:b1-A2} \emph{Functional bounds.} $g_i \in [a, b]$
almost surely, with $a, b \in \RR$ public, $a < \mu_0 < b$, and
$\mu_0 - a \ge \eta_{\mathrm{B2}} > 0$ (nontriviality margin certified by
\Cref{lem:h0-spec}). Admission requires all these bounds.
\item\label{ass:b1-A3} \emph{Strategy boundedness.} $\Lambda$ is a
fixed measurable function of past scores with
$\Lambda([a,b]^{i-1}) \subseteq [0, \lambda_{\max}]$ for every $i$, where
$\lambda_{\max} := 1/(\mu_0 - a)$.
\item\label{ass:b1-A4} \emph{$H_0$ specification.} Under the null $H_0$,
$\EE_{H_0}[g_i \mid \mathcal{F}_{i-1}] \le \mu_0$ for all $i \ge 1$. The
construction of $\mu_0$ from a reference distribution $\mathsf{Q}$ of
unwatermarked task-relevant models is \Cref{lem:h0-spec} (\Cref{app:b2}).
\end{enumerate}
\end{definition}

\begin{theorem}[Statistical soundness via Ville, restated]\label{thm:soundness-statistical-restated}
We prove \Cref{thm:soundness-statistical} (Section~4): under
\ref{ass:b1-A1}--\ref{ass:b1-A4}, the process $(E_n)_{n \ge 0}$ of
\eqref{eq:b1-eprocess} is a non-negative
$(\mathcal{F}_n, \PP_{H_0})$-supermartingale with $\EE_{H_0}[E_0] = 1$, so
for every $\alpha \in (0, 1)$ and horizon $n_{\max} \in \NN$,
\begin{multline}
\PP_{H_0}\!\bigl[\exists\, n \le n_{\max} : E_n \ge 1/\alpha\bigr]\\
= \PP_{H_0}\!\bigl[\textstyle\sup_{1 \le n \le n_{\max}} E_n \ge 1/\alpha\bigr]
\le \alpha .
\label{eq:b1-anytime}
\end{multline}
Hence the \OPAL adaptive rule
$\tau^\star := \min\{n \le n_{\max} : E_n \ge 1/\alpha\}$
(with $\min\emptyset = +\infty$) satisfies
$\PP_{H_0}[\tau^\star \le n_{\max}] \le \alpha$. For any
$(\mathcal{F}_n)$-stopping time $\tau \le n_{\max}$ a.s.,
$\EE_{H_0}[E_\tau] \le 1$ \citep{ville1939etude}.
\end{theorem}

\begin{proof}
We work under $\PP_{H_0}$ and write $\EE := \EE_{H_0}$ and
$\EE_{i-1}[\,\cdot\,] := \EE[\,\cdot \mid \mathcal{F}_{i-1}]$. Steps~1--3
show $(E_n)$ is a non-negative supermartingale. Steps~4--5 apply Ville.

\paragraph{Step 1 ($M_i \ge 0$ a.s.).}
By \ref{ass:b1-A3}, $0 \le \lambda_i \le 1/(\mu_0 - a)$. By
\ref{ass:b1-A2}, $g_i \ge a$. If $g_i \ge \mu_0$, then
$M_i = 1 + \lambda_i(g_i - \mu_0) \ge 1$. If $g_i < \mu_0$, then since
$\lambda_i \ge 0$,
\begin{align*}
M_i &\ge 1 + \lambda_i\,(a - \mu_0)
= 1 - \lambda_i\,(\mu_0 - a) \\
&\ge 1 - \frac{1}{\mu_0 - a}\cdot(\mu_0 - a)
= 0,
\end{align*}
using $\lambda_i \le 1/(\mu_0 - a)$ and $\mu_0 - a > 0$. Both cases give
$M_i \ge 0$.

\paragraph{Step 2 ($\EE_{i-1}[M_i] \le 1$).}
Since $\lambda_i = \Lambda(g_1, \dots, g_{i-1})$ is
$\mathcal{F}_{i-1}$-measurable, it factors out:
\[
\EE_{i-1}[M_i]
= 1 + \lambda_i\!\bigl(\EE_{i-1}[g_i] - \mu_0\bigr),
\]
well-posed since \ref{ass:b1-A1} gives $X_i \perp \mathcal{F}_{i-1}$. By
\ref{ass:b1-A4}, $\EE_{i-1}[g_i] - \mu_0 \le 0$, and by \ref{ass:b1-A3},
$\lambda_i \ge 0$. Hence $\EE_{i-1}[M_i] \le 1$.

\paragraph{Step 3 ($E_n$ is a non-negative supermartingale).}
Adaptedness: $E_n = \prod_{i=1}^{n} M_i$ is $\mathcal{F}_n$-measurable.
Integrability: Steps~1--2 and induction give
$\EE[E_n] \le \dots \le \EE[E_0] = 1$, so $E_n \in L^1$.
Non-negativity: $E_0 = 1$ and $M_i \ge 0$ (Step~1). Supermartingale:
$E_{n-1} \ge 0$ is $\mathcal{F}_{n-1}$-measurable, so by Step~2,
$\EE_{n-1}[E_n] = E_{n-1}\,\EE_{n-1}[M_n] \le E_{n-1}$.

\paragraph{Step 4 (Ville's inequality).}
By Step~3, $(E_n)$ is a non-negative $(\mathcal{F}_n)$-supermartingale
with $\EE[E_0] = 1 < \infty$. Ville's inequality~\citep{ville1939etude}, in the
measure-theoretic form of \citet[Lemma~1]{howard2020timeuniform}
(see also \citealp{shafer2019game}), applied to
$E_n$ at $u = 1/\alpha$ gives
\begin{equation}
\PP_{H_0}\!\left[\sup_{n \ge 0} E_n \ge 1/\alpha\right]
\;\le\; \frac{\EE[E_0]}{1/\alpha} \;=\; \alpha.
\end{equation}

\paragraph{Step 5 (conclusion).}
$\{\exists\, n \le n_{\max} : E_n \ge 1/\alpha\}
\subseteq \{\sup_{n \ge 0} E_n \ge 1/\alpha\}$, so monotonicity of $\PP$
gives \eqref{eq:b1-anytime}. Under $\min\emptyset = +\infty$ this event is
exactly $\{\tau^\star \le n_{\max}\}$. Finally $\EE_{H_0}[E_\tau] \le 1$ for
any $(\mathcal{F}_n)$-stopping time $\tau \le n_{\max}$ a.s.\ is Doob's
optional-stopping theorem on the non-negative supermartingale $E_n$.
\end{proof}

\subsection{$H_0$ Specification and $\mu_0$ Calibration}
\label{app:b2}

We construct the null-mean bound $\mu_0$ required by \ref{ass:b1-A4}
and the margin $\eta_{\mathrm{B2}}$ required by \ref{ass:b1-A2}, and certify
that $\mu_0$ satisfies \ref{ass:b1-A4} for the empirical reference class
with confidence $\ge 1 - \alpha'$. Composed with the Ville bound of
\Cref{thm:soundness-statistical}, this gives combined Type-I error
$\le \alpha + \alpha'$ (with integer enforcement in \Cref{app:b3}).

\subsubsection*{Setup}

We import the notation of \Cref{app:b1} (probability space, filtration
$\mathcal{F}_i$, bounded functional $g_i \in [a, b]$, betting cap
$\lambda_{\max} := 1/(\mu_0 - a)$). The sample space of this subsection is
the calibration randomness.

\paragraph{Empirical reference set.}
Let $\mathcal{R} := \{M_1', \dots, M_K'\}$ be a public reference set of
$K \ge 1$ unwatermarked models trained independently on the same task as
$M$, and $\mathsf{Q} := \mathrm{Unif}(\mathcal{R})$. The \OPAL prototype
instantiates $\mathcal{R}$ with $K = 20$ independently seeded, randomly
initialized ResNet-18 instances, unwatermarked by construction, as
untrained stand-ins for independently trained models.

\paragraph{Population and empirical statistics.}
For $M_k' \in \mathcal{R}$, let
$\mu_k^\star := \EE_{X \sim \mathsf{P}}[g(M_k', W, X)] \in [a, b]$ and
$\mu^\star := \max_{1 \le k \le K} \mu_k^\star$. With per-model calibration
budget $J \ge 1$, draw $X_{k,j} \stackrel{\mathrm{i.i.d.}}{\sim} \mathsf{P}$
($k \le K$, $j \le J$) and form
\[
\hat{\mu}_k \;:=\; \frac{1}{J}\sum_{j=1}^{J} g(M_k', W, X_{k,j}),
\qquad
\hat{\mu}_{\max} \;:=\; \max_k \hat{\mu}_k.
\]

\begin{definition}[Calibration hypotheses]\label{def:b2-hyp}\leavevmode
\begin{enumerate}[label=(B2.\arabic*),ref=(B2.\arabic*),leftmargin=*]
\item\label{ass:b2-1} \emph{Reference class.}
$\mathcal{R} = \{M_k'\}_{k=1}^{K}$ is a public, fixed set of $K \ge 1$
models, each produced by an honest training run on the same task as $M$
with no access to $W$. Put $\mathsf{Q} := \mathrm{Unif}(\mathcal{R})$.
\item\label{ass:b2-2} \emph{Bounded functional.} For every
$M' \in \mathcal{R}$ and every $x$ in the support of $\mathsf{P}$,
$g(M', W, x) \in [a, b]$ with $a < b$ public.
\item\label{ass:b2-3} \emph{Calibration-sample independence.} The
calibration probes $\{X_{k,j} : 1 \le k \le K,\, 1 \le j \le J\}$ are
mutually independent, each $X_{k,j} \sim \mathsf{P}$, drawn from a
randomness source independent of the fresh dispute-time probe randomness.
\item\label{ass:b2-4} \emph{Probe-distribution match.} The $\mathsf{P}$
used at calibration is the $\mathsf{P}$ used at dispute time: the
dispute-time probes $X_i$ of \ref{ass:b1-A1} are i.i.d.\ from the same
$\mathsf{P}$ under which $\mu_k^\star$ was computed.
\end{enumerate}
\end{definition}

\begin{lemma}[$H_0$ specification / $\mu_0$ calibration]\label{lem:h0-spec}
Assume \ref{ass:b2-1}--\ref{ass:b2-4}. Let $\alpha' \in (0, 1/2)$ and
define the calibration slack
\begin{equation}
\varepsilon_J \;:=\; (b - a)\,\sqrt{\frac{\log(K/\alpha')}{2J}}.
\label{eq:b2-eps}
\end{equation}
Let $\mu_0 := \hat{\mu}_{\max} + \varepsilon_J$. Then, over the calibration
randomness $\{X_{k,j}\}$,
\begin{equation}
\PP_{\mathrm{cal}}\!\bigl[\,\mu_0 \ge \mu^\star\,\bigr]
\;\ge\; 1 - \alpha'.
\label{eq:b2-main}
\end{equation}
Consequently, on $\mathcal{E}_{\mathrm{cal}} := \{\mu_0 \ge \mu^\star\}$,
for every model $M$ with $\EE_X[g(M, W, X)] \le \mu^\star$ (in particular
every $M \in \mathcal{R}$) and every $i \ge 1$,
\[
\EE_{H_0}\!\bigl[g_i \mid \mathcal{F}_{i-1}\bigr] \;\le\; \mu_0,
\]
which is exactly \ref{ass:b1-A4}.

\smallskip
\noindent\emph{Nontriviality.} If in addition
$\mu^\star - a \ge \eta_{\mathrm{B2}} + \varepsilon_J$ for some
$\eta_{\mathrm{B2}} > 0$, then on $\mathcal{E}_{\mathrm{cal}}$ the
calibrated $\mu_0$ obeys $\mu_0 - a \ge \eta_{\mathrm{B2}}$. This establishes
the lower-margin condition in \ref{ass:b1-A2}, with finite cap
$\lambda_{\max}=1/(\mu_0-a)\le1/\eta_{\mathrm{B2}}$.
Admission must also check the upper bound $\mu_0<b$ in \ref{ass:b1-A2}.
Detection power additionally requires an alternative with positive drift.

\smallskip
\noindent\emph{Calibration scope.} The bound is established for the empirical
$\mathsf{Q} = \mathrm{Unif}(\mathcal{R})$, not the population of all
unwatermarked models. Extending $\EE_X[g(M, W, X)] \le \mu^\star$ from
$M \in \mathcal{R}$ to a deployed $M \notin \mathcal{R}$ is a modelling
assumption, not a consequence of this lemma. The 256-model held-out study evaluates
this calibration coverage. With $\mu_0$ calibrated over the $K = 20$
reference instances above ($\hat{\mu}_k = \mu_k^\star$ exactly, since the
prototype's probe space is a finite set of $64$ probes enumerated in
full, hence $\alpha' = 0$), the betting e-process at $\alpha = 2^{-10}$
with $n_{\max} = 2000$, run with an Uchida key embedded in a pretrained
ResNet-18, falsely accepts $3$ of $256$ held-out unwatermarked ResNet-18
instances drawn from the same initialization pipeline as $\mathcal{R}$
with disjoint seeds. All three accepted instances have exact null mean
above the calibrated $\mu_0$. They therefore violate the conditional-mean
premise: the reference calibration does not cover these instances.
The conditional Ville bound of \Cref{thm:soundness-statistical} does not
apply to them.
Raising $K$ or adding a positive $\varepsilon_J$ covers more of the
null-mean tail at a cost in detection power.
\end{lemma}

\begin{proof}
Throughout, $\PP_{\mathrm{cal}}$ is probability under the calibration
randomness alone, $\EE_X$ expectation under a fresh $X \sim \mathsf{P}$
independent of it, and $\PP_{H_0}$ the dispute-time probability of
\Cref{thm:soundness-statistical}.

\paragraph{Step 1 (inner concentration via Hoeffding).}
Fix $k$. By \ref{ass:b2-3} the
$g(M_k', W, X_{k,1}), \dots, g(M_k', W, X_{k,J})$ are i.i.d., and by
\ref{ass:b2-2} each lies in $[a, b]$, with common mean $\mu_k^\star$. The
one-sided \citet{hoeffding1963probability} inequality gives, for $t > 0$,
$\PP_{\mathrm{cal}}[\hat{\mu}_k \le \mu_k^\star - t]
\le \exp(-2 J t^2 / (b - a)^2)$. Setting $t = \varepsilon_J$ as in
\eqref{eq:b2-eps},
\begin{align*}
\PP_{\mathrm{cal}}\!\bigl[\hat{\mu}_k \le \mu_k^\star - \varepsilon_J\bigr]
&\;\le\; \exp\!\Bigl(-\tfrac{2 J (b-a)^2 \log(K/\alpha')/(2J)}{(b-a)^2}\Bigr)\\
&= \frac{\alpha'}{K}.
\end{align*}

\paragraph{Step 2 (outer union bound).}
With bad events
$\mathcal{B}_k := \{\hat{\mu}_k \le \mu_k^\star - \varepsilon_J\}$,
Step~1 and a union bound give
$\PP_{\mathrm{cal}}[\bigcup_k \mathcal{B}_k]
\le \sum_k \PP_{\mathrm{cal}}[\mathcal{B}_k] \le K \cdot \alpha'/K = \alpha'$.
On $\bigcap_k \mathcal{B}_k^{c}$, for
$k^\star \in \arg\max_k \mu_k^\star$,
$\hat{\mu}_{\max} \ge \hat{\mu}_{k^\star}
> \mu_{k^\star}^\star - \varepsilon_J = \mu^\star - \varepsilon_J$,
whence $\mu_0 = \hat{\mu}_{\max} + \varepsilon_J > \mu^\star$, yielding
\eqref{eq:b2-main}.

\paragraph{Step 3 (\ref{ass:b1-A4} on $\mathcal{E}_{\mathrm{cal}}$).}
Condition on $\mathcal{E}_{\mathrm{cal}} = \{\mu_0 \ge \mu^\star\}$ and let
$M$ satisfy $\EE_X[g(M, W, X)] \le \mu^\star$. The dispute-time scores
$g_i = g(M, W, X_i)$ are functions of the probes
$X_i \stackrel{\mathrm{i.i.d.}}{\sim} \mathsf{P}$, which by \ref{ass:b2-3}
are independent of the calibration randomness and by \ref{ass:b1-A1}
independent of $\mathcal{F}_{i-1}$. Hence
\[
\EE_{H_0}\!\bigl[g_i \mid \mathcal{F}_{i-1}\bigr]
= \EE_X\!\bigl[g(M, W, X)\bigr]
\le \mu^\star \le \mu_0,
\]
using $X_i \perp \mathcal{F}_{i-1}$ with $X_i \sim \mathsf{P}$ (Step~2 of
\Cref{thm:soundness-statistical}), the population bound on $M$, and the
conditioning on $\mathcal{E}_{\mathrm{cal}}$. This is \ref{ass:b1-A4}.

\paragraph{Step 4 (nontriviality and admission).}
Under $\mu^\star - a \ge \eta_{\mathrm{B2}} + \varepsilon_J$, on
$\mathcal{E}_{\mathrm{cal}}$,
$\mu_0 - a \ge \mu^\star - a \ge \eta_{\mathrm{B2}} + \varepsilon_J
\ge \eta_{\mathrm{B2}}$, the nontriviality clause of \ref{ass:b1-A2}, with
finite cap $\lambda_{\max} = 1/(\mu_0 - a) \le 1/\eta_{\mathrm{B2}}$.
Failure of the lower-margin check implies
$\hat{\mu}_{\max} < \mu^\star - \varepsilon_J$, an event contained in
$\bigcup_k \mathcal{B}_k$ from Steps~1--2. Its probability is at most
$\alpha'$. Admission separately checks $\mu_0<b$.
Rejecting an inadmissible test produces no acceptance and adds no Type-I error.
\end{proof}

\subsection{E-Process Strategy Enforcement}
\label{app:b3}
\label{lem:eprocess-enforcement}
The following integer relation connects extracted score openings to the
statistical test by enforcing exact arithmetic and predictable bets.
The conditional-mean premise must be justified by calibration and admission.

\subsubsection{Clipped Scores and Predictable Bets}

Set $S=2^{16}$, $D=S^2=2^{32}$, $B=2^{32}$, $T=2^{72}$,
$K=32$, and $H=512$.
Carrier coordinates are signed 16-bit integers and features are signed
24-bit integers. For projection $y_k$ and credential bit $b_k$, constrain
\begin{align}
 (2b_k-1)y_k&=Sz_k+r_k,&0\le r_k<S,\notag\\
 u_k&=\min\{S/2,\max\{-S/2,z_k\}\}.
 \label{eq:app-score}
\end{align}
This is floor division even for negative inputs.
For example, a signed projection of $-1$ gives $z_k=-1$ and $r_k=S-1$.
Applying the sign after division would change the test.
The test uses the score $u_k/S$, with no approximation to a hyperbolic tangent.

The squared-norm bounds are $\|a_k\|_2^2\le2^{31}$ and
$\|\phi\|_2^2\le2^{47}$, hence $|y_k|\le2^{39}$.
Model conversion, including ties-to-even rounding, precedes the integer
relation and is recomputed under the registered numerical profile.

For the registered cutoff $0\le\mu<S/2$, define
$c=\lfloor D/[2(\mu+S/2)]\rfloor$.
At step $i$, put $m=i-1$, $A_m=\sum_{j<i}u_j$,
$Q_m=\sum_{j<i}u_j^2$, and $x_+=\max(x,0)$.
The first bet is $l_1=c$. Subsequent bets satisfy
\[
 l_i=\min\{c,\lfloor N_m/D_m\rfloor\},
\]
where
\begin{align*}
 N_1&=10S(A_1-\mu)_+,&D_1&=S,\\
 N_m&=D(m-1)(A_m-m\mu)_+ &&(m\ge2),\\
 D_m&=\max\{mQ_m-A_m^2,m(m-1)\} &&(m\ge2).
\end{align*}
The $m=1$ branch uses the declared variance fallback $1/10$.
For $m\ge2$, this formula divides the positive empirical excess by the
unbiased sample variance floored below at $1/S^2$.
Each bet depends only on preceding scores.
For nonnegative $N$ and positive $D_m$, the capped quotient equivalently obeys
\[
 0\le l\le c,\quad lD_m\le N,\quad
 l<c\ \Longrightarrow\ N<(l+1)D_m.
\]
The last comparison excludes arbitrary smaller bets.
All comparisons use bounded integer encodings.

\subsection{Capital, Completeness, and Validity}

For an active step set $f_i=D+l_i(u_i-\mu)$ and constrain
\[
 W_{i-1}f_i=DU_i+R_i,\qquad 0\le R_i<D.
\]
The cap ensures $D/2\le f_i\le3D/2$.
Starting from $W_0=B$, the clipped policy sets $W_i=\min\{T,U_i\}$.
Capital freezes at $T$ on first crossing.
A noncrossing trajectory ends at $H$ with an inconclusive verdict.
Every earlier active capital must be below $T$.

\begin{proposition}[Represented-test completeness]
For valid bounded inputs, the clipped policy uniquely determines its score
bank, bets, capital trajectory, and first-crossing outcome.
An honest proof of either an accepting or an inconclusive outcome
satisfies the relation.
\end{proposition}
\begin{proof}
Euclidean division fixes each quotient and remainder.
Equation~\eqref{eq:app-score} fixes the scores, and the prefix statistics fix
each bet. Capital division and first-crossing constraints fix the remaining
state by induction. Backend completeness applies to this assignment.
\end{proof}
Whether a marked model crosses within $H$ is a question of detection power.

Fix the detector, credential, model, cutoff, and policy before issuing probes.
If $\EE[u_i\mid\mathcal F_{i-1}]\le\mu$, then
\[
 \EE[f_i/D\mid\mathcal F_{i-1}]
 =1+(l_i/D)(\EE[u_i\mid\mathcal F_{i-1}]-\mu)\le1.
\]
Downward division and capping imply
$\EE[W_i\mid\mathcal F_{i-1}]\le W_{i-1}$ until stopping.
Capital is constant thereafter.
Ville's inequality gives crossing probability at most $B/T=2^{-40}$.
For finite $H$, the result also follows from $\EE[W_H]\le B$ and
$W_H=T$ on acceptance. This conditional theorem needs no empirical
estimate near $2^{-40}$.

For independent uniform probes with replacement from 32 fixed slots,
the premise is exactly $\sum_k u_k\le32\mu$.
It concerns the represented bank, not an unrounded mean.
The issued challenge fixes the probe stream, while the registered rule fixes
each bet from preceding scores. The filtration used to establish
predictability excludes future probe indices. The claimant cannot adapt its model,
detector, cutoff, or strategy to the issued stream.

\subsection{Native/Common Hit Policy}

The four-method experiment adds a sequential test to each native detector.
For a sampled slot let $h_i\in\{0,1\}$ indicate a credential match.
Use $g_i=h_i-1/2$, $\mu_0=1/4$, and $\lambda_i=1/2$.
The circuit enforces
\[
 W_{i-1}(5+4h_i)=8U_i+r_i,\qquad 0\le r_i<8.
\]
Active capital becomes $U_i$ and its actual value freezes at first crossing,
without clamping to $T$.
If $\EE[h_i\mid\mathcal F_{i-1}]\le3/4$, the expected factor is at most one.
The same proof gives level $2^{-40}$.
For uniform probes from 32 slots, this premise means at most 24 hits.

Native and sequential outcomes are separate outputs.
An all-hit bank crosses at probe 236.
At 26 hits, the ideal expected log increment is about 0.007573 per probe.
Dividing $40\log 2$ by this drift gives about 3,661 probes, a power diagnostic
rather than an expected stopping-time theorem.
A model at the native acceptance boundary may therefore remain inconclusive
at $H=512$.

\subsection{Rounding Margins and Arithmetic Bounds}

For the same clipped-policy factors, let $I_0=V_0=B$,
$I_i=I_{i-1}f_i/D$, and $V_i=\lfloor V_{i-1}f_i/D\rfloor$ before capping.
The rounding loss satisfies
\begin{align*}
 I_i-V_i&=(f_i/D)(I_{i-1}-V_{i-1})+e_i,\\
 &\hspace{1em}0\le e_i\le(D-1)/D.
\end{align*}
Thus $V_i\le I_i$: rounding cannot create an earlier crossing.
A sufficient path-specific margin is $I_n\ge T+L_n$, where
$L_0=0$ and $L_i=(f_i/D)L_{i-1}+(D-1)/D$.
The uniform bound $L_n<2((3/2)^n-1)$ can be loose.
Completeness concerns the exact integer test.

\begin{table}[t]
\centering\small
\caption{Key clipped-policy bounds. Signs, branch selectors, maxima, and
remainders are constrained. Written endpoints are inclusive.}
\begin{tabular}{lp{0.48\columnwidth}}
\toprule
Quantity & Bound\\
\midrule
$|y_k|$ & $\le2^{39}$\\
$u_k+S/2$ & $0$ through $2^{16}$\\
$\mu$ & $0$ through $2^{15}-1$\\
$l_i$ & $0$ through $c\le2^{16}$\\
$|A_m|$, $Q_m$ & $<2^{24}$, $<2^{39}$\\
$mQ_m$, $A_m^2$ & $<2^{48}$\\
$N_m$ for $m\ge2$ & $<2^{65}$\\
Uncapped bet quotient & $\le2^{47}$\\
$f_i$ & $2^{31}$ through $3\cdot2^{31}$\\
$W_i$, $W_{i-1}f_i$ & $\le2^{72}$, $<2^{105}$\\
$U_i$, $R_i$ & $<2^{73}$, $<2^{32}$\\
\bottomrule
\end{tabular}
\end{table}

All constraint differences in the complete clipped relation are below
$2^{128}$, below the BLS12-381 scalar modulus.
An attainable endpoint such as the uncapped quotient $2^{47}$ requires
48 bits if represented directly.
Final-output ranges alone do not constrain an internal quotient or branch.

The factor upper bound also limits power.
No clipped-policy trajectory crosses before step 69 since
$(3/2)^{68}<2^{40}$.
At $\mu=0$, an all-maximal stream crosses at step 69.
At $\mu=26204$ it can first cross at step 512, whereas at
$\mu\ge26205$ the maximum factor cannot accumulate $2^{40}$ within the horizon.
A statistically valid policy must therefore also be evaluated for detection power.

\subsection{Calibration and Population Admission}

Enumeration computes each reference model's exact 32-slot mean.
Taking the ceiling of the largest reference mean removes within-bank
sampling error, but leaves uncertainty about future models.
For $n$ independent reference models and a future model drawn from the
same fixed distribution, a maximum-reference tolerance bound gives
\[
 \Pr_{\rm cal}\{\text{population mass above cutoff}>\delta\}
 \le(1-\delta)^n.
\]
At $n=32$ and confidence 95\%, $\delta=1-0.05^{1/32}\approx0.08937$.
This does not cover adversarial selection after observing calibration.
With population exception $\delta_{\rm pop}$ and calibration failure
$\beta$, a deployment bound is at most $\alpha+\delta_{\rm pop}+\beta$,
before other failure terms.

The clipped experiment uses 32 reference and 64 held-out variants per key
on one pretrained checkpoint, with three keys.
The cutoff adds a fixed 656-unit cushion, or 0.010009765625 in score units.
The cushion is a design choice, not a confidence certificate.
Two seed-42 held-out means exceed their cutoff.
Neither crosses on its recorded diagnostic stream.
There are no crossings among the 192 variants.
These are not independently trained networks, and fixed diagnostic streams
do not establish fresh random-session guarantees.

For one fixed detector, zero events in 64 independent trials would give
the one-sided 95\% binomial upper limit
$1-0.05^{1/64}\approx0.04573$.
A deterministic set of variant seeds alone does not justify that sampling
model. Pooling keys does not establish universal coverage.

Operational admission needs a justified null class or a distributional
provenance model with explicit exception accounting.
Checking whether the challenged model itself has mean below $\mu$ cannot
be a universal admission rule: a marked alternative should have a larger mean.
Without that population argument, computation can be verified but the
statistical ownership assessment remains inconclusive.

\section{Proofs of Cryptographic Security}
\label{app:cryptographic}

This appendix proves knowledge extraction, joint zero knowledge, and
function-hiding for the complete registered relation.
The score core of \Cref{app:kzg-mul-coeff} is linked to registration
and to the exact arithmetic of \Cref{app:b3} through shared commitments.

\begin{algorithm}[!ht]
\caption{\OPAL{} functional commitment and complete private verification.
The coefficient identity is detailed in \Cref{app:kzg-mul-coeff}.}
\label{alg:opal-fc}
\small
\begin{algorithmic}[1]
\STATE \textbf{Setup}: authenticate the degree-bounded SRS and bases
\STATE \textbf{Register}: commit to detector coefficients and credentials
\STATE \textbf{Prove}: bind the registration, model, policy, and issued stream
\STATE Commit once to each coefficient and raw score using Pedersen bases
\STATE Link registered polynomial coefficients to those commitments
\FOR{each required inner product}
\STATE Apply fresh factor and product masks from \Cref{app:b5}
\STATE Prove the hidden product and its linked middle coefficient
\ENDFOR
\STATE Prove the (P3) decoder and (P4)--(P8) arithmetic over the same commitments
\STATE Bind all components to the same context and transcript
\STATE \textbf{Verify}: check shared commitments, links, and all proof components
\RETURN Validity of the declared registered decision
\end{algorithmic}
\end{algorithm}

\subsection{Knowledge-Soundness for $\Rfh$}
\label{app:b4}
\label{app:extraction}

The extraction argument joins the registered detector, its polynomial
evaluation, and the integer decision.
The public statement fixes commitments, model features, policy, issued
probes, context, stopping index, and verdict. Scores, coefficients,
credential bits, and commitment randomness remain private.

\subsubsection{Registered Coefficients and Independent Bases}

For each factor, the registration link proves
\[
 C_F=\sum_{j<d}f_jG_j+u_FG_d,\qquad V_j=f_jG+r_jH,
\]
with a shared response for every $f_j$.
Two accepting Sigma challenges extract the same coefficients in both equations.

The algebraic representations include every public base, including the
independent Bulletproofs generators $J_j$.
For extra terms $\sum_jB_j(\tau)J_j$, a reduction embeds a discrete-log
challenge into a selected independent base with nonzero coefficient at
$\tau$, while sampling $\tau$.
Guessing the selected base incurs a polynomial loss.
If all independent-base coefficients vanish at $\tau$, a nonzero
coefficient polynomial permits recovery of $\tau$ by root finding.

After expanding extracted openings and accounting for those bases,
a failed separation of the two SRS rows yields known polynomials $A,B$,
not both zero, satisfying
\[
 A(\tau)G+B(\tau)H=0.
\]
If $B(\tau)\ne0$, a reduction that sampled $\tau$ recovers
$\log_GH=-A(\tau)/B(\tau)$.
Otherwise, factoring a nonzero polynomial among $A,B$ and testing its roots
against $[\tau]_2$ recovers $\tau$.
This reduction assumes hardness for the SRS actually published, including
the extra second-group powers used by the verifier.

\subsubsection{The Extracted Product and Score}

After row separation, factor rerandomization changes only the $H$ row.
The shifted-low check forces degree at most
$\Delta-s=d-2$.
The high check forces divisibility by $X^d$.
The score link identifies the middle coefficient with the value committed
in $C_y$.

Extracted hidden openings satisfy
$F(z)=v_F$, $A(z)=v_A$, and $c(z)=v_c$.
The multiplication Sigma argument gives $v_c=v_Fv_A$.
Since the polynomials precede $z$, a false product has at most
$\Delta$ admissible roots.
Two Sigma challenges per branch and $\Delta+1$ distinct opening points
give the multi-round extraction tree.
This is the setting for multi-round Fiat--Shamir extraction
\citep{attema2022fiat}.
The root count bounds the algebraic step. The full soundness argument also
accounts for adaptive oracle queries.

\subsubsection{Joining the Arithmetic Relation}

Pedersen binding identifies the extracted coefficients and raw scores
with the arithmetic extractor's openings.
The arithmetic relation enforces credential bitness, ranges, norm caps,
signed score conversion, predictable bets, capital division, and first
crossing. Appendix~\ref{app:statistics} gives the integer semantics and
bounds. Its transcript binds all preceding proof bytes and the complete
context. A witness that changes a polynomial score between the two
components would violate a binding or extraction assumption.

Combining this extraction with the fixed-statement simulation in
Appendix~\ref{app:privacy} establishes Theorems~\ref{thm:soundness-cryptographic} and~\ref{thm:zk-fh}
under their stated assumptions.
The complete transcript requires a composed security analysis rather than
the concrete constants of an isolated score proof.
The argument establishes the registered integer relation.
Statistical admission, registrar chronology, and current owner consent
are separate conditions of an ownership assessment.

\subsubsection{Native-to-Common Composition}

The four-method comparison uses Groth16 for both native and common proofs.
Let $k$ be the original private detector, $b$ its payload, and
$T_f$ the deterministic compilation for family $f$.
A registration certificate opens the original and common commitments to
$k$ and $T_f(k)$, with the same payload.
The online proof opens that common registration and enforces
$y_j=\langle T_f(k)_j,\phi\rangle$ together with the native decoder and
sequential policy.

For Uchida and DeepSigns, compilation pads a projection row with zeros.
For TwinMark it computes
$C_j=V_j\operatorname{diag}(D_j)V_j^\top$ and uses
$T_f(k)_j=\operatorname{vec}(C_j)$.
For Adi it forms the tensor product of a valid one-hot image selector
and target label. Distinct indices and one valid target per slot are
constrained. These certificates exclude arbitrary affine vectors that
do not represent an original native detector.

Under Groth16 knowledge soundness and commitment binding, the two extracted
witnesses agree on their shared registration.
The joined relation therefore establishes the original registered
detector's represented decision.
Groth16 supplies zero knowledge for each fixed public statement.
The verifier independently authenticates the model-derived features,
checks the matching certificate, and verifies the online proof and
authorization. The common algebraic interface serves all four families.
The released circuits specialize the decoder by family, so their verification
keys are reusable across detector keys within that family and horizon.
Registration conversion has a separately measured cost.

\subsection{Zero-Knowledge of the Complete Linked Proof}
\label{app:b5}
\label{app:privacy}

\subsubsection{Groups, Setup, and Shared Commitments}

Work in prime-order pairing groups over $\FF_p$, with independent bases $G,H$.
Here $H$ denotes a group base, rather than the statistical horizon.
The validated SRS contains
$G_i=\tau^iG$ through $\Delta=2d$ and
$H_i=\tau^iH$ through $s=d+2$, with $\tau\ne0$.
Its second-group powers are
$[1]_2,[\tau]_2,[\tau^d]_2,[\tau^s]_2$.
The authenticated setup is generated honestly and the prover does not learn
$\tau$. Consistency checks verify power relations, not erasure.

The argument assumes discrete-log hardness, hardness of recovering $\tau$
from this actual SRS, and algebraic adversaries in the algebraic group model
\citep{fuchsbauer2018algebraic}.
Hash-derived generators and Fiat--Shamir challenges use independent,
domain-separated random oracles.
The compatible Bulletproofs argument must provide knowledge extraction and
auxiliary-input zero knowledge for fixed external Pedersen commitments over
these bases. The component interfaces follow the Pedersen variant of KZG
and the arithmetic construction in Appendix D of Bulletproofs
\citep{kate2010constant,bunz2018bulletproofs}.
Their composition is established below.

Coefficient commitments $V_j=x_jG+r_jH$ and score commitments
$C_y=yG+r_yH$ are shared verbatim by the polynomial, registration-link,
and arithmetic proofs. The verifier checks that these commitments are identical across components.
The outer proof samples each fresh scalar commitment once, then fixes it as
an input to every component. Reusing the same hidden value with an unrelated
commitment would not establish this link.

\subsubsection{Hiding Factor Evaluations}

A registered factor has the form
\[
 F(X)=\sum_{j<d}f_jX^j+u_FX^d,\qquad C_F=F(\tau)G.
\]
Every occurrence receives fresh independent masks
$\eta_0,\eta_1\in\FF_p$.
At opening point $z\notin\{0,\tau\}$, publish
\begin{align}
 C'_F&=C_F+\eta_0H+\eta_1H_1,\notag\\
 E_F&=F(z)G+(\eta_0+z\eta_1)H.
 \label{eq:factor-masks}
\end{align}
The mask matrix is
\[
 \begin{pmatrix}1&\tau\\1&z\end{pmatrix},
 \qquad \det=z-\tau\ne0.
\]
For every fixed registered witness, $C'_F$ is uniform and $E_F$ remains
uniform conditional on $C'_F$.
The hidden-opening pairing determines
$\Pi_F=(C'_F-E_F)/(\tau-z)$.
The same construction applies to the second factor $A$,
whose coefficient reversal makes the desired inner product the
$X^{d-1}$ coefficient of $FA$.

\subsubsection{Hiding the Product Split}

Write $FA=q+yX^{d-1}+X^dp_c$, with $\deg q\le d-2$.
Sample $\ell,t,h_0,h_1$ independently and set
\begin{align}
 L&=q(\tau)G+\ell H,\notag\\
 T_c&=yG_{d-1}+tH,\notag\\
 P&=p_c(\tau)G+h_0H+h_1H_1,\notag\\
 C_c&=L+T_c+\tau^dP,\notag\\
 R(X)&=\ell+t+X^d(h_0+h_1X),\notag\\
 E_c&=(FA)(z)G+R(z)H.
 \label{eq:split-masks}
\end{align}
We write $T_c$ to distinguish this commitment from the capital threshold.
The mask coordinates of $(L,T_c,P,E_c)$ have matrix
\[
 \begin{pmatrix}
 1&0&0&0\\0&1&0&0\\0&0&1&\tau\\1&1&z^d&z^{d+1}
 \end{pmatrix},
 \qquad \det=z^d(z-\tau)\ne0.
\]
These four messages are therefore jointly uniform for every fixed witness.
Conditioning on the fixed external commitment $C_y$ does not affect the
fresh masks. The shifted messages are $\tau^sL$ and $\tau^dP$, and
the opening quotient is $\Pi_c=(C_c-E_c)/(\tau-z)$.

\subsubsection{A Fixed-Statement Simulator}

The simulator preserves the registration and shared scalar commitments.
It samples the five stage-one points $C'_F,C'_A,L,T_c,P$ uniformly and
computes their shifted dependencies using the setup trapdoor.
It derives $z$ from the ordinary transcript, then samples
$E_F,E_A,E_c$ uniformly and computes the three opening quotients.
The determinant arguments hold conditional on the stage-one transcript
for every nonexceptional $z$.

For the representation, shared-score, and multiplication Sigma protocols,
sample responses and a final challenge $e$, then recover the announcements
by reversing the verification equations.
The affine response maps give the honest joint distribution.
Only this final Sigma challenge is programmed in each CFT core.
Fresh announcement entropy bounds collisions with earlier oracle queries.
No discrete logarithm of a fixed registered commitment is required.
The points $z=0$ and $z=\tau$ are exceptional challenge events accounted for
in the random-oracle reduction.

Registration links are simulated with their standard Sigma simulation
over the fixed registered commitments.
Finally, auxiliary-input zero knowledge replaces the arithmetic proof
over the same external commitments and context.
This sequence simulates the linked private proof.
Fresh independent masks permit the same hybrid across sessions,
retaining all declared public features, verdicts, and stopping indices.

The setup trapdoor used by this simulator is a proof device.
It does not supply an owner signing key.
Simulation of the authenticated outer wrapper requires the authorized
signing functionality, as described in Appendix~\ref{app:authorization}.

\subsection{Function-Hiding and Public Outputs}
\label{app:b6}

\begin{definition}[Same-public-output comparison]
\label{def:same-accept}
Two detector witnesses are compared only for a common public statement:
the same registration commitments, model features, issued probes, policy,
session context, stopping index, and verdict.
Function-hiding concerns the proof view beyond this declared information.
\end{definition}

The fixed-statement simulator of \Cref{app:b5} takes no detector witness.
Both real views can therefore be replaced by the same simulated view,
giving function-hiding by a hybrid argument.
Fresh randomness extends the argument over authorized sessions while
preserving their public outputs.
A sequence of verdicts or stopping indices can itself reveal information.
The authorization and attempt policy in \Cref{app:refinements} controls
access to those outputs.

The argument covers the verifier's full view under the stated setup,
algebraic-group, random-oracle, and auxiliary-input arithmetic assumptions.
It establishes joint privacy of the messages and does not require the
verifier to supply proof randomness.

\section{Complete Verification Architectures and Costs}
\label{app:supporting}

\OPAL{} specifies the registered detector and sequential decision that a
proof must certify. CFT/KZG and Groth16 realize this task differently.
Table~\ref{tab:headline} separates complete realizations from the algebraic
components in the dimension sweep.

\paragraph{Component costs.}
At $(d,n)=(128,80)$ the specialized score bundle is constructed in
$\OpalProverMs$\,ms and verifies in $\OpalVerifierMs$\,ms with
$\OpalProofBytes$ bytes. The corresponding Groth16 component uses
$\GrothProverMs$\,ms, $\GrothVerifierMs$\,ms, and $\GrothProofBytes$ bytes.
The bundle size is constant across the measured dimension sweep.
Its verifier includes a fixed pairing batch and an $O(d)$ public-feature
fold. These component measurements exclude the complete (P1)--(P8) relation.

\paragraph{Complete costs.}
The five matched complete cases use identical features, probe indices,
numerical policy, and decisions. Their registration commitments differ.
The CFT path links polynomial score proofs to a Bulletproofs arithmetic
argument through scalar commitments and registration proofs.
The Groth16 path checks its own registration openings, private scores, and
sequential arithmetic within one circuit. It does not compress or verify
the CFT transcript. Both implement \OPAL's registered sequential task.

The complete CFT composition has mean proving time 140.124\,s.
Of the 720,785-byte payload, 33 registration links occupy 475,728 bytes
and 4,160 scalar commitments occupy 199,680 bytes.
Together they account for 93.7\% of the payload, making compact registration
links a direct target for reducing communication.
Groth16's proof is 192 bytes and takes 4.424\,s to construct with parameters
loaded. Its succinct proof covers the complete circuit, including checks
that the CFT path connects with separate proofs.
Public inputs, model extraction, authorization, setup, and key loading
are reported separately in \Cref{app:review-evidence}.

\paragraph{Setup and privacy.}
The CFT SRS can be reused within its authenticated degree bound.
Its local generation benchmark is not a distributed ceremony and
does not demonstrate trapdoor erasure.
Groth16 setup belongs to a circuit shape, not to each detector key.
Private coefficients can vary under one verifying key when they are
witnesses of a common circuit.
The four-method implementation uses family-specific circuits over the common
algebraic interface. Each online verification key is reused across detector
keys within its family and horizon. Registration-conversion certificates
bind the native detector to its common representation.
The common relation and registered private inputs determine the certified
watermark claim. The backend determines how to prove that relation and the
resulting setup, computation, and communication costs.

\section{Multi-Owner Threshold Extensions}
\label{app:refinements}
\label{app:authorization}

\subsection{Registration and Model Inspection}

The registrar authenticates an immutable registration of the detector and credential,
owner identities, policy, verification-key digest, and session budget.
Identity and chronology come from its provenance process.
A proof establishes possession and correct use of the registered witness,
rather than independently establishing legal ownership.

The verifier authenticates an immutable model-file snapshot with SHA256 and
extracts features from those same bytes.
It also authenticates preprocessing and the public audit inputs.
Collision resistance binds these external objects to the public statement.
A model digest without independently recomputed features would leave the
model-to-score link unchecked.

\subsection{Fresh Authorization and Attempt Accounting}

The tested wrapper uses Ed25519 signatures from two distinct owners among
three registered identities.
Each approval covers the registration, model, session, challenge, public
instance, and proof digest.
The verifier rejects insufficient approvals, duplicate signers, and signatures
for a different context.

Probe indices are sampled independently with
\texttt{secrets.randbelow(32)} after registration and model binding.
The verifier stores the authoritative stream and checks it at verification.
A separate nonce identifies the session.
Atomic consumption rejects replay, including across verifier processes.
The budget is charged when a challenge is issued, even if a proof is
abandoned. Otherwise repeated aborts could select favorable streams.
For $J$ authorized attempts satisfying their conditional null premises,
a union bound gives at most $J2^{-40}$ statistical error before other
failure terms. Repeated registrations require the same accounting.

The private-proof simulator does not forge owner signatures.
The authorized signing functionality signs the simulated proof digest,
just as it signs a real digest.
This is post-processing of indistinguishable proof views with the same
public authorization policy.
It is not a claim of simulation extractability or security after exposure
of setup or owner signing secrets.

\subsection{Long-Term Custody and Shared Ownership}
\label{app:e-threshold}

The owner retains its detector, payload, and commitment randomness.
Loss of these secrets cannot be repaired from public commitments.
Encrypted backups and threshold custody can support recovery by authorized
parties. A recovery and revocation policy belongs to registry governance.

KZG-checked shares can supply a threshold reconstruction of the detector.
The combiner learns the reconstructed witness.
Consequently custody reconstruction alone does not establish that several
owners approved a later dispute.
Fresh signatures from $t$ distinct registered owners establish current
consent even if an earlier combiner retained the witness, provided the signing
keys remain protected.

The custody measurement uses $t=4$, $N=16$, and $d=128$.
Checking 512 selected-share openings takes 380.93\,ms and interpolation takes
15.35\,$\mu$s. This measurement uses a disclosed benchmark vector with
coordinates $0,\ldots,127$.
The separate two-of-three authorization session tests current consent.
Neither measurement establishes the scaling of distributed private proving,
a dealerless key-generation service, or a full revocation service.

\subsection{Public Outputs Across Sessions}

The model features, policy, verdict, and stopping time are declared public.
Different outcomes may reveal information about a detector.
Fresh proof randomness supports repeated fixed-statement zero-knowledge
hybrids, but it does not conceal information already implied by the sequence
of public outputs.
A deployment therefore needs access control and attempt accounting in
addition to proof privacy.

\subsection{Threshold Composition and Setup}
\label{app:d2}

\begin{corollary}[Custody and current consent]
\label{thm:threshold}
Assume binding of authenticated KZG share commitments, completeness of
reconstruction, unforgeability of the owner signature scheme, and security
of the complete private proof.
Threshold reconstruction supplies a valid single-owner witness to the
prover. Requiring $t$ distinct current approvals additionally binds acceptance
to the registered authorization policy.
\end{corollary}
\begin{proof}
The combiner checks selected shares against the registered commitments and
interpolates the same witness used by the private proof.
An accepted session without the required current consent must contain
a forged approval, a substituted context, or a failure of a checked component.
The private proof still enforces the registered relation.
Threshold custody changes witness availability, whereas signatures
establish current consent. The latter add public authorization data to
the session, so complete transcripts are not byte-identical.
\end{proof}

\begin{proposition}[Setup trust condition]
\label{thm:trapdoor-erasure}
The complete CFT argument requires a correctly formed SRS whose trapdoor
is unknown to the prover. Public power-consistency checks alone do not
establish this condition.
\end{proposition}
\begin{proof}
A party can generate mutually consistent powers while retaining their
exponent. Such a transcript passes the consistency equations.
A trusted generation process or a separately validated update ceremony
must therefore justify the unknown-trapdoor assumption.
\end{proof}
The benchmark measures local parameter generation and validation.
It does not implement a dealerless ceremony or claim a concrete ceremony
failure probability.


\section{KZG-mul-coeff Inner-Product Protocol}
\label{app:kzg-mul-coeff}

\OPAL{} computes quadratic-form scores through univariate polynomial
multiplications. The KZG-mul-coeff argument identifies each inner product
with the product's middle coefficient. The reference string is linear in
$d$. This appendix describes the coefficient check and its component
benchmarks. The complete private construction adds fresh masking,
registration links, and the arithmetic proof of \Cref{app:cryptographic}.
Group and security conventions follow that appendix.

\subsection{Structured Reference String}
\label{app:kzg-srs}

A single trapdoor $\alpha \in \mathbb{F}_q^{\times}$ is sampled at
setup and discarded (\Cref{thm:trapdoor-erasure}).
The SRS is
\begin{gather*}
\bigl\{[\alpha^i]_1\bigr\}_{i=0}^{2d} \subset \mathbb{G}_1,
\quad
[1]_2,\; [\alpha]_2,\; [\alpha^d]_2,\; [\alpha^{s}]_2 \in \mathbb{G}_2, \\
h \in \mathbb{G}_1 \;\text{(NUMS blinding base)}, \\
\bigl\{[\alpha^i h]_1\bigr\}_{i=0}^{s} \subset \mathbb{G}_1 \;\text{(paired blinding row)},
\end{gather*}
where $s := 2d - (d-2) = d + 2$ is the degree-check shift.
The two extra $\mathbb{G}_2$ powers $[\alpha^d]_2, [\alpha^{s}]_2$
support the coefficient-binding check below and add $192$ bytes. The
paired blinding row $\{[\alpha^i h]_1\}_{i=0}^{s}$ lets every coefficient
commitment and the score anchor $T_y$ carry a Pedersen blinder that
cancels in both pairing checks, with the complete joint masking proved in \Cref{app:b5}. The
h-row base $h$ is the same NUMS element as the Pedersen blinding base
$H$ of \Cref{app:cryptographic}, i.e.\ $H := h$, so one blinding base
serves both the score commitment $C_y$ and the h-row.
This reference string is sampled with an independent trapdoor
and truncated at $[\alpha^{2d}]_1$, so it is linear in $d$. The truncation enforces the degree bound below: no power $[\alpha^{j}]_1$ with
$j > 2d$ exists under $\alpha$, so the forgery witness $[\alpha^{2d+1}]_1$
is unavailable to any prover.
The SRS totals $48(3d{+}4) + 384$ bytes: the $2d{+}1$ monomial powers and
the $(d{+}3)$-element h-row (whose $i{=}0$ entry is $h$ itself) in
$\mathbb{G}_1$, plus the four $\mathbb{G}_2$ elements. This is $19{,}008$
bytes at $d{=}128$ and about $145$\,KB at $d{=}1024$.

\subsection{Single Inner-Product Sub-Protocol}
\label{app:kzg-ip}

Fix $w, a \in \mathbb{F}_q^d$ committed under the KZG basis
$C_w = [w(\alpha)]_1, C_a = [a_{\mathrm{rev}}(\alpha)]_1$ with
$a_{\mathrm{rev}}[i] := a[d{-}1{-}i]$. We first describe the score-revealing coefficient check for $y=a^\top w$.
The private completion replaces revealed evaluations with the hidden
openings of \Cref{app:b5}.

\paragraph{Reduction.}
Let $c(X) := a_{\mathrm{rev}}(X) \cdot w(X) \in \mathbb{F}_q[X]$, of
degree $\le 2d - 2$. The inner product is its coefficient of $X^{d-1}$:
$a^\top w = [c(X)]_{X^{d-1}}$.

\paragraph{Split identity.}
Decompose $c(X) = q(X) + y \cdot X^{d-1} + X^d \cdot p(X)$ with
$\deg q \le d{-}2$ and $\deg p \le D - d$ (where $D = \deg c$). The contribution $\sum_{i \ne d-1} c_i [\alpha^i]_1$ from the remaining
coefficients is split between the h-row-blinded low and high blocks $C_{\mathrm{lo}}'$ (indices
$\le d{-}2$) and $C_{\mathrm{hi}}'$ (indices $\ge d$) of the coefficient
binding below. The verifier reconstructs the product commitment from
the score anchor and these two blocks,
\[
C_c^{\mathrm{impl}} \;:=\; T_y \;+\; C_{\mathrm{lo}}' \;+\; C_{\mathrm{hi}}',
\qquad
T_y := y \cdot [\alpha^{d-1}]_1 + \rho_t\, h,
\]
so the only slot-$(d{-}1)$ contribution to the g-row part of
$C_c^{\mathrm{impl}}$ is $y$. The score-revealing regression sets
$\rho_t = 0$ and reveals $y$. The score-component hiding configuration
keeps $\rho_t$ uniform and commits $y$ as $C_y$ (\Cref{app:cryptographic}).

\paragraph{Coefficient binding.}
The reconstruction $C_c^{\mathrm{impl}}$ is \emph{invariant} under the
slot-$(d{-}1)$ exchange
$(y,\, C_{\mathrm{lo}}'{+}C_{\mathrm{hi}}') \mapsto
(y+\delta,\; (C_{\mathrm{lo}}'{+}C_{\mathrm{hi}}') - \delta[\alpha^{d-1}]_1)$.
A prover holding the full SRS could therefore reveal an arbitrary
$y' = a^\top w - \delta$ by placing $\delta$ in slot $d{-}1$ of the low or high block, and the batched opening below, which binds only
the sum $C_c^{\mathrm{impl}}$, would still accept. To bind $y$ to the
genuine coefficient $c_{d-1}$ we pin slot $d{-}1$ of those blocks to
zero. The prover sends the four h-row Pedersen-blinded commitments
\begin{gather*}
C_{\mathrm{lo}}' := \sum_{i=0}^{d-2} c_i [\alpha^i]_1 + \rho_{\mathrm{lo}}\, h,\\
C_{\mathrm{lo}}^{\mathrm{sh}\prime} := \sum_{i=0}^{d-2} c_i [\alpha^{i+s}]_1 + \rho_{\mathrm{lo}}\, [\alpha^{s} h]_1,\\
C_{\mathrm{hi}}' := \sum_{i=d}^{D} c_i [\alpha^i]_1 + \rho_{\mathrm{hi}}\, [\alpha^{d} h]_1,\\
C_p' := \sum_{i=d}^{D} c_i [\alpha^{i-d}]_1 + \rho_{\mathrm{hi}}\, h,
\end{gather*}
with the blinder shared inside each pair. The shared randomness makes the
pairs collinear on the h-row,
\begin{equation}
C_{\mathrm{lo}}^{\mathrm{sh}\prime} = \alpha^{s}\, C_{\mathrm{lo}}',
\qquad
C_{\mathrm{hi}}' = \alpha^{d}\, C_p',
\end{equation}
so the two binding identities
\begin{align}
\text{(deg bound)}\quad & e\bigl(C_{\mathrm{lo}}', [\alpha^{s}]_2\bigr)
  \overset{?}{=} e\bigl(C_{\mathrm{lo}}^{\mathrm{sh}\prime}, [1]_2\bigr),
  \label{eq:kzg-degbound}\\
\text{(divisibility)}\quad & e\bigl(C_{\mathrm{hi}}', [1]_2\bigr)
  \overset{?}{=} e\bigl(C_p', [\alpha^{d}]_2\bigr)
  \label{eq:kzg-divis}
\end{align}
hold exactly: the $\rho_{\mathrm{lo}}, \rho_{\mathrm{hi}}$ terms cancel on
both sides, so the checks constrain only the unblinded coefficient parts.
Identity~\eqref{eq:kzg-degbound} forces $\deg C_{\mathrm{lo}}' \le d-2$: a
coefficient at index $\ge d-1$ would require the witness element
$[\alpha^{(d-1)+s}]_1 = [\alpha^{2d+1}]_1$, which lies beyond the SRS
ceiling $[\alpha^{2d}]_1$ and cannot be committed.
Identity~\eqref{eq:kzg-divis} forces $X^d \mid C_{\mathrm{hi}}'$
under the row-separation argument of \Cref{app:b4}, so $C_{\mathrm{hi}}'$ carries no coefficient below index $d$.
Neither block has a slot-$(d{-}1)$ coefficient, so the only g-row
contribution to that slot of $C_c^{\mathrm{impl}}$ is $y$, and
slot-$(d{-}1)$ pinning (hence soundness) is unchanged. Because
$\rho_{\mathrm{lo}}, \rho_{\mathrm{hi}}$ are uniform, $C_{\mathrm{lo}}'$
and $C_{\mathrm{hi}}'$ are each uniform in $\mathbb{G}_1$, hence perfectly
hiding. The reconstruction now carries a nonzero h-sector,
\begin{equation}
C_c^{\mathrm{impl}} = [c(\alpha)]_1 + \hat c(\alpha)\, h,
\quad
\hat c(X) = (\rho_t + \rho_{\mathrm{lo}}) + \rho_{\mathrm{hi}}\, X^d,
\end{equation}
which the batched opening must absorb.

\paragraph{Batched product check.}
Sample challenges $r, \rho \in \mathbb{F}_q$. The prover sends the
evaluations
\begin{equation}
v_w := w(r),\quad
v_a := a_{\mathrm{rev}}(r),\quad
v_c := c(r)
\end{equation}
together with the h-part opening value $\hat v := \hat F(r)$, where
$\hat F(X) := \rho^2\, \hat c(X) = \rho^2\bigl((\rho_t + \rho_{\mathrm{lo}})
+ \rho_{\mathrm{hi}}\, X^d\bigr)$. The single batched quotient now carries
both a g-row and an h-row part,
\begin{gather*}
Q := \bigl[q_\Sigma(\alpha)\bigr]_1 + \bigl[q_{\hat F}(\alpha)\, h\bigr],\\
q_\Sigma := \frac{\Sigma - v_\Sigma}{X - r},
\quad
q_{\hat F} := \frac{\hat F - \hat v}{X - r},
\end{gather*}
with $\Sigma(X) := w + \rho\, a_{\mathrm{rev}} + \rho^2\, c$ and
$v_\Sigma := v_w + \rho v_a + \rho^2 v_c$. The constant
$(\rho_t + \rho_{\mathrm{lo}})$ term of $\hat F$ is annihilated once its
value $\hat v$ is subtracted, so
$q_{\hat F} = \rho^2 \rho_{\mathrm{hi}}\,(X^d - r^d)/(X - r)$ has degree
$d-1$ and is committed on the public h-row. The verifier accepts iff
\begin{enumerate}\itemsep1pt
\item $v_c \overset{?}{=} v_w \cdot v_a$ (scalar arithmetic),
\item the coefficient-binding identities~\eqref{eq:kzg-degbound}
and~\eqref{eq:kzg-divis} hold, and
\item the one-shot pairing identity
\begin{multline*}
e\bigl(C_w + \rho\,C_a + \rho^2 C_c^{\mathrm{impl}} - v_\Sigma [1]_1
  - \hat v\, h,\; [1]_2\bigr) \\
\overset{?}{=}\;
e\bigl(Q,\; [\alpha]_2 - r\,[1]_2\bigr)
\end{multline*}
holds.
\end{enumerate}
The $-\hat v\, h$ term discharges the h-sector that $C_{\mathrm{lo}}',
C_{\mathrm{hi}}'$ inject into $C_c^{\mathrm{impl}}$. For the
score-revealing configuration the proof artifacts are
$(C_{\mathrm{lo}}', C_{\mathrm{lo}}^{\mathrm{sh}\prime}, C_{\mathrm{hi}}',
C_p', y, v_w, v_a, v_c, \hat v, Q)$, i.e.\ $5\,\mathbb{G}_1 +
5\,\mathbb{F}_q = 400$ bytes per inner product: $\hat v$ is the one added
scalar, and the $C_{pq} \to C_{\mathrm{hi}}'$ substitution keeps the
group count at five (the anchor collapses to the verifier-side product
$y\,[\alpha^{d-1}]_1$). The deployed function-hiding configuration
instead ships $T_y$ and the Pedersen commitment $C_y$ with a Schnorr link
(\Cref{app:cryptographic}), folded into the bundle of
\Cref{app:kzg-bundle}.

\paragraph{Soundness.}
After extraction and row separation, a false product of degree at most
$2d$ has at most $2d$ roots at the opening challenge.
The degree and divisibility checks force the middle coefficient to equal
the linked score. The full adaptive Fiat--Shamir argument, including
independent auxiliary generators and shared arithmetic commitments, is
given in \Cref{app:b4}. The algebraic root count alone is not a concrete
security bound for the complete transcript.

\paragraph{Completeness.}
The h-sector of the left side of the pairing identity is
$(\rho^2 \hat c(\alpha) - \hat v)\, h = (\hat F(\alpha) - \hat F(r))\, h
= (\alpha - r)\, q_{\hat F}(\alpha)\, h$, exactly the h-part of
$e(Q, [\alpha]_2 - r[1]_2)$. The anchor and coefficient blinders enter
$C_c^{\mathrm{impl}}$ only through $\hat c(\alpha)\, h$, which $\hat v$
subtracts, so the honest ($\alpha$-erased) prover, committing
$q_{\hat F}$ on the public h-row $\{[\alpha^i h]_1\}_{i=0}^{s}$, satisfies the identity. Omitting $\hat v$ leaves the h-sector $\hat F(\alpha)$,
which is not $(X-r)$-divisible, so the honest proof would be rejected.
Transmitting $\hat v$ restores completeness.

\paragraph{Complete function-hiding.}
Marginal hiding of separate commitments does not establish joint privacy
after evaluations are disclosed.
The complete protocol uses fresh two-coordinate masks for factor
openings and four independent masks for the product split.
Their full-rank maps and fixed-statement simulator are given in
\Cref{app:b5}. Hidden score commitments are shared with the arithmetic
proof. The revealed-evaluation equations above describe the algebraic
component, not the complete private transcript.

\subsection{Rank-$r$ Bundle and Hiding}
\label{app:kzg-bundle}

For $Q = \sum_{k=1}^{r} a_k b_k^{\top}$ and $n$ public probes
$\phi_1, \dots, \phi_n$, set $\Phi := \sum_{i=1}^{n} \rho_\phi^{i} \phi_i$
for a challenge $\rho_\phi$. The raw affine scores $y_i$ of
\Cref{eq:functional} satisfy
\begin{equation}
\begin{aligned}
\sum_{i=1}^{n} \rho_\phi^{i} y_i
&=
\sum_{k=1}^{r} \bigl(a_k^{\top}W\bigr) \cdot \bigl(b_k^{\top}\Phi\bigr)
\\[-2pt]
&\quad+ \langle b_{\mathrm{lin}}, \Phi \rangle
\;+\; c_{\mathrm{const}} \cdot \sum_i \rho_\phi^{i}.
\end{aligned}
\end{equation}
The identity applies to raw scores. Shared commitments link each $y_i$
to the arithmetic constraints that compute its bounded score $g_i$.
The affine bundle runs \Cref{app:kzg-ip} $2r+1$ times: once per
$a_k^\top W$ and $b_k^\top\Phi$, plus once for
$b_{\mathrm{lin}}^\top\Phi$. Schnorr multiplication proofs join the
Pedersen-committed factor products, and a scalar commitment binds
$c_{\mathrm{const}}$. The $2r+1$
KZG quotients combine under a second challenge $\rho_\star$ into one
$\mathbb{G}_1$ quotient and one multi-pairing. The Schnorr and product
sub-proofs travel in challenge--response form: the wire carries their
responses and the two derived challenges, and the verifier recomputes
each sigma commitment from the responses, replays the bundle
transcript, and accepts only if the replayed challenges equal the
transmitted ones.

\paragraph{Pedersen hiding.}
To upgrade function-hiding to statistical commitment-hiding, pad each
committed factor by a random monomial past its degree:
\begin{align*}
w'(X) &:= w(X) + \rho_w \cdot X^d, \\
a'_{\mathrm{rev}}(X) &:= a_{\mathrm{rev}}(X) + \rho_a \cdot X^d.
\end{align*}
Then $C_w = [w(\alpha)]_1 + \rho_w [\alpha^d]_1$ is statistically
uniform in $\mathbb{G}_1$ as $\rho_w$ varies, slot $[\alpha^d]_1$
acting as Pedersen base. The inner-product coefficient is preserved: cross-terms
$\rho_w X^d a_{\mathrm{rev}}$ and $\rho_a X^d w$ land only at positions
$\ge d$ and $\rho_w \rho_a X^{2d}$ only at $2d$, so
$[c(X)]_{X^{d-1}} = a^\top w$ still holds. Now $\deg c$ grows
$2d{-}2 \to 2d$, costing one extra slot $[\alpha^{2d}]_1$. The verifier
identity, opening, and pairing are unchanged, pads absorbed into
$(v_w, v_a, v_c)$. Each padded commitment adds one MSM term.
Fresh occurrence masks and their joint simulation are supplied by
\Cref{app:b5}. Padding alone does not establish complete transcript privacy.

\subsection{Empirical Performance}
\label{app:kzg-bench}

\Cref{tab:opal-bench} reports the function-hiding
KZG-mul-coeff score component across watermark width
$d \in \{16, \dots, 1024\}$ at $n_{\mathrm{probes}}{=}80$, $r{=}2$
(per-seed medians of thirty warm repeats across ten seeds, pinned to
the eight performance cores of a hybrid x86-64 host, over BLS12-381). Each inner product carries the
coefficient-binding witnesses of \Cref{app:kzg-ip}, and the $W$- and
$\Phi$-side bundles run in parallel on prover and verifier. One score-component
bundle uses a constant $\OpalProofBytes$\,B in both $n$
and $d$, the verifier is a constant pairing batch plus the $O(d)$
commitment to the folded public probe vector, and the prover grows
quasilinearly, consistent with the $\widetilde{\mathcal{O}}(rd\log d)$
bundle prover. The comparison with Groth16 is discussed in \Cref{app:supporting}, with costs in \Cref{tab:headline}.

\begin{table}[!ht]
\centering
\caption{KZG-mul-coeff score-component proof on BLS12-381 across watermark width
$d$ ($n_{\mathrm{probes}}{=}80$, $r{=}2$, coefficient-binding enabled,
per-seed medians). The $d{=}128$ row aggregates the same per-seed samples
as \OPAL's operating-point row in \Cref{tab:headline}, which reports
their means.}
\label{tab:opal-bench}
\small
\begin{tabular}{r rrrr}
\toprule
$d$ & setup\,(ms) & prove\,(ms) & verify\,(ms) & proof\,(B) \\
\midrule
16 & 0.78 & 7.34 & 2.00 & 3456 \\
32 & 1.05 & 8.74 & 2.03 & 3456 \\
64 & 1.58 & 10.03 & 2.07 & 3456 \\
128 & 2.65 & 13.78 & 2.17 & 3456 \\
256 & 4.83 & 22.88 & 2.34 & 3456 \\
512 & 9.27 & 56.65 & 3.12 & 3456 \\
1024 & 18.15 & 102.90 & 4.28 & 3456 \\
\bottomrule
\end{tabular}

\end{table}

\section{Detector Definitions and Experimental Detail}
\label{app:experiments}
\label{app:review-evidence}

\subsection{Training and Access Profiles}

The native comparison uses the official 50,000-image CIFAR-10 training split
and all 10,000 test images. The ImageNet ResNet-18 V1 encoder is frozen.
Each head has a linear $512$-to-$32$ layer, ReLU, and a linear $32$-to-$10$
classifier. Head training reuses authenticated features computed by the
encoder from the images.
The baseline is trained for 25 epochs using AdamW, learning rate 0.003,
batch size 512, and weight decay $10^{-4}$.
Owner-key seeds are 42, 137, and 271.
Keys and wrong-key material are fixed before optimization.

Uchida, TwinMark, and Adi heads are fine-tuned for 50 epochs using AdamW,
learning rate 0.0005, batch size 512, weight decay $10^{-4}$,
and gradient norm cap 5.
Uchida uses sigmoid projection loss weighted by 0.01.
Its compact weight vector averages the first 32 input coordinates across
the 32 output units of the representation layer.
This is a declared adaptation of the original convolutional-layer setting.
Adi uses trigger cross-entropy with weight 1 on 32 selected abstract images
and independently assigned target labels.

DeepSigns uses the author's four-term activation-center regularizer on
the signed pre-ReLU layer. The classifier still applies ReLU.
Training uses RMSprop for 50 epochs, batch size 32, initial learning rate
0.001, $\rho=0.9$, $\epsilon=10^{-8}$, and learning-rate decay
$0.001$ per step. The two regularizer weights are 0.01.
Extraction averages the first 50 class-0 training inputs.
This configuration was fixed before the three-key evaluation.
This compact layer and audit subset adapt the author's larger example.

TwinMark uses the supplied SM-Feat implementation, including native key
derivation, stable feature normalization, feature-only objective, auxiliary
keyed-anchor term, and family decision.
Its dimensions are $d=32$, $r=16$, $K=32$, and $L=256$.
Carrier work is scheduled every fourth training batch.
The feature and auxiliary carrier loss weights are 1.50881 and 0.616596,
with $m_{\rm SM}=1.055107$, $\sigma_{\min}=0.001$,
$\psi_\gamma=8.049332$, and normalization $\epsilon=10^{-8}$.
The second-moment moving average uses momentum 0.99 and three warmup epochs.
This experiment measures the feature-access detector, not the dual-access
or logit-multiplexing configuration
\citep{karim2026stealknowledgeinheritmark}.

\begin{table*}[t]
\centering\small
\caption{Native readouts and utility of the twelve marked heads.
Triples follow seeds 42, 137, and 271. The unmarked baseline accuracy is
85.85\%. Every family rejects its six baseline/wrong-key controls.}
\label{tab:utility}
\begin{tabular}{lccc}
\toprule
Method & Matches out of 32 & Test accuracy (\%) & Sequential stopping indices\\
\midrule
Uchida & 32, 32, 32 & 86.27, 86.30, 86.44 & 236, 236, 236\\
DeepSigns & 29, 27, 31 & 85.97, 86.03, 86.08 & 371, 512 (inconclusive), 356\\
TwinMark SM-Feat & 26, 28, 26 & 86.15, 86.42, 86.33 & 512, 512, 512 (all inconclusive)\\
Adi & 32, 32, 32 & 85.78, 85.68, 85.79 & 236, 236, 236\\
\bottomrule
\end{tabular}
\end{table*}

\subsection{Exact Native Decisions}

\paragraph{Projection methods.}
Uchida decodes a nonnegative projection to one.
DeepSigns decodes a strictly positive projection to one.
Both report native bits and bit-error rate.
The comparison additionally declares a cutoff of at least 26/32 matches,
rather than attributing a universal binary threshold to either original
white-box detector.

Projection coefficients and public weight or mean vectors use scale 4096.
An integer threshold of zero implements Uchida's rule, and a threshold of
one implements DeepSigns' strict positivity.
No saturation is applied.

\paragraph{TwinMark.}
For normalized carrier features, the public uncentered second moment is
$\Sigma=L^{-1}\sum_\ell u_\ell u_\ell^\top$.
Private factors give
$W_k=V_k\operatorname{diag}(D_k)V_k^\top$ and
$s_k=\operatorname{tr}(W_k\Sigma)$, with $D_k$ entries in $\{-1,+1\}$.
The payload does not enter score construction.
The two tests each receive significance level $0.0005$, for a total of 0.001.
At $K=32$, the vote test accepts at 26 sign matches, decoding zero as $+1$.
Indeed, the fair-binomial tails at 25 and 26 are approximately
0.0010512 and 0.0002675.

The native decision also includes a matched-score branch.
For payload signs $b_k\in\{-1,+1\}$, put
$A=\sum_kb_ks_k$ and $B_s=\sum_ks_k^2$.
The real-valued test requires
\[
 A>0,\quad B_s>0,\quad A^2\ge2\log(2000)B_s.
\]
The represented test uses
\[
 A>0,\quad B_s>0,\quad
 10^6 A^2\ge15201805 B_s.
\]
The coefficient is the ceiling of $10^6\,2\log(2000)$.
It conservatively excludes a ratio interval of width about
$8.09\cdot10^{-8}$ above the mathematical boundary.
It does not emulate every floating-point operation of the native code.
The final decision is the OR of the vote and matched branches.
The positive-$A$ guard excludes large negative correlations.

TwinMark factors use scale 4096 and public moments use scale 65536.
Compiling $C_{kij}=\sum_rD_{kr}V_{kir}V_{kjr}$ introduces no further
rounding, so the integer native contraction and common affine form
are algebraically equal.
The total score scale is $2^{40}$.
All native and represented decisions agree on the measured fixtures.
The native family-test bound requires mutually independent fair payload
signs that are also independent of the entire null score construction.

\paragraph{Adi.}
The public pool consists of the original authors' abstract images 1--64.
The verifier computes all model predictions using native floating-point
argmax, with first-index tie breaking.
The private credential selects 32 distinct indices and one target label
per index. At most $0.2\cdot32$ errors means at least 26 target hits.
The common coefficients select entries from the public 64-by-10 one-hot
prediction table.
The proof protects indices and targets within this declared pool.
The original backdoor ground-truth condition remains an external condition.

\paragraph{Quantization.}
For two vectors rounded at scale $Q$ without clipping, let $e=1/(2Q)$.
The dot-product perturbation is bounded by
$e\|x\|_1+e\|a\|_1+de^2$.
The experiment archives both floating and represented readouts and directly
counts sign, hit, argmax, and verdict changes.
There are no per-slot bit or argmax changes across the 36 cases.
Integer proof validity alone would not establish this agreement.

\subsection{Public Model Work and Online Proof Costs}

Public feature extraction uses an NVIDIA GeForce RTX 4090 encoder and CPU
head and summary computation, with PyTorch 2.12.0+cu130.
The recorded extraction timings below use the same model fixtures as the
proof comparison. Proof timings use twelve workers on an Intel Core i7-14700K.
Exact reconstruction follows the recorded CUDA/float profile.

\begin{table}[t]
\centering\small
\caption{Public extraction and cached native readout medians over nine cases
per family, measured separately from proof construction. Extraction includes
authentication, loading, preprocessing, inference, and summary construction.
Cached readout excludes inference.}
\begin{tabular}{lrrr}
\toprule
Method & Images & Extract (ms) & Readout (ms)\\
\midrule
Uchida & 0 & 25.36 & 0.0176\\
DeepSigns & 50 & 122.92 & 0.0180\\
TwinMark & 256 & 243.84 & 0.4558\\
Adi & 64 & 129.00 & 0.0060\\
\bottomrule
\end{tabular}
\end{table}

Adi's original plaintext path evaluates only the selected 32 triggers.
Ten warmed repetitions per case give median pixel-to-argmax costs of
15.97\,ms for those 32 and 35.23\,ms for the private profile's full pool of 64.
These exclude file authentication, loading, and proof work.

\begin{table*}[t]
\centering\small
\caption{Private online proof distributions, median [minimum, maximum]
over nine cases per method and representation, using twelve workers.
Parameters are loaded. Verification includes proof decoding.
Every compressed Groth16 proof is 192 bytes, excluding public inputs.}
\begin{tabular}{llrr}
\toprule
Method & Relation & Prove (s) & Verify (ms)\\
\midrule
Uchida & Native & 1.12 [1.06, 1.24] & 10.41 [10.34, 10.95]\\
 & Common & 1.73 [1.68, 1.80] & 10.40 [10.32, 10.57]\\
DeepSigns & Native & 1.12 [1.09, 1.21] & 10.38 [10.30, 10.63]\\
 & Common & 1.70 [1.67, 1.78] & 10.37 [10.31, 10.51]\\
TwinMark & Native & 14.12 [13.92, 14.27] & 15.00 [14.79, 15.46]\\
 & Common & 51.62 [51.31, 52.24] & 15.61 [15.37, 16.07]\\
Adi & Native & 0.38 [0.34, 0.42] & 10.25 [10.20, 10.52]\\
 & Common & 1.20 [1.16, 1.30] & 10.25 [10.20, 10.44]\\
\bottomrule
\end{tabular}
\end{table*}

Each native or common online statement has 1,550 public field elements,
including features padded to 1,024 entries and 512 probe indices.
Conversion statements have 22 field elements.
Each native or common registration occupies 64 bytes.
These are separate from the proof, model files, and owner approvals.

\begin{table*}[t]
\centering\small
\caption{One-time setup inventory and registration certificates.
PK and VK denote proving and verification keys. Bridge measurements are
medians over six registered keys per family. Inventory rows sum the four
family-specific parameter sets. Setup excludes key serialization.}
\begin{tabular}{lrrrr}
\toprule
Inventory & CRSs & VK (bytes) & PK (MiB) & Setup (s)\\
\midrule
Four native online circuits & 4 & 299,168 & 664.60 & 18.84\\
Four common online circuits & 4 & 299,168 & 1,807.28 & 53.07\\
Additional compilation bridges & 4 & 5,792 & 2,138.69 & 62.10\\
\midrule
Bridge & Prove (s) & Verify (ms) & PK (bytes) & Setup (s)\\
\midrule
Uchida & 2.29 & 2.30 & 69,835,344 & 2.19\\
DeepSigns & 2.26 & 2.31 & 69,835,344 & 2.17\\
TwinMark & 62.56 & 3.67 & 2,058,450,816 & 56.47\\
Adi & 1.12 & 2.31 & 44,452,944 & 1.26\\
\bottomrule
\end{tabular}
\end{table*}

The common algebraic interface standardizes raw-score evaluation and connects
each family's decoder to the registered sequential policy.
The implementation specializes circuits by family, with each verification
key reusable across detector keys at a fixed horizon.
Loading and validating the common proving keys takes 6.583, 6.581, 174.125, and 5.958\,s
for Uchida, DeepSigns, TwinMark, and Adi, respectively.
Native loads range from 2.479 to 52.108\,s.
Peak process memory across each family's native, common, and conversion
work is 1,640.7, 2,076.3, 22,530.8, and 1,986.0\,MiB in the same order.

\subsection{Complete Realizations of the Registered Sequential Task}

The CFT and Groth16 implementations use different registration commitments
but identical numerical policies and inputs in five matched cases.
The clipped-score cases use three marked registrations and
two controls on one ImageNet-pretrained ResNet-18.
Each mark uses a least-norm update to the first 128 classifier weights,
targeting signed projection margin 0.5.
Carrier coefficients use scale 4096 and model weights use scale $2^{20}$.
On the same nonrandom 128-image validation subset, the unmarked model
classifies 96 images correctly, versus 94, 95, and 96 for the marked models.
This is a local utility check, separate from the four-method study's
complete CIFAR-10 test-set evaluation.
The score relation uses 32 credential bits and 32 carrier rows of width
$d=128$, with 512 probes sampled from their decoded scores.
These rows instantiate the common affine score interface.
Three registered cutoff profiles use separate parameter sets.
A separate fresh CFT dispute tests two-of-three owner authorization.

\begin{table}[t]
\centering\small
\caption{Measured complete CFT composition. Registration links and shared
scalar commitments account for 93.7\% of the 720,785-byte payload.}
\begin{tabular}{lr}
\toprule
Component & Bytes\\
\midrule
32 private score proofs & 43,008\\
33 registration links & 475,728\\
4,160 shared scalar commitments & 199,680\\
Arithmetic proof & 2,369\\
\bottomrule
\end{tabular}
\end{table}

The five-case averages in Table~\ref{tab:headline} include proof encoding
and decoding, with parameters loaded.
Across three cutoff profiles, CFT SRS generation averages 24.938\,ms
and arithmetic-generator derivation averages 39.057\,s.
Each serialized parameter set occupies 19,048 bytes.
Checked loading rebuilds the generators and averages 39.351\,s.

Groth16 parameter generation averages 5.121\,s over the three profiles.
Generator initialization takes 15.504\,ms on the first profile and is cached.
Including initialization, mean setup takes 5.127\,s.
Each proving key occupies 187,642,560 bytes and reloads in 19.315\,s on average.
Public parameters occupy 31,688 bytes and load in 15.373\,ms.
The complete Groth16 statement has 652 public field elements.
Registration occupies 1,584 bytes for CFT and 64 bytes for Groth16.

The fresh authorized CFT session proves in 141.310\,s.
Verification takes 28.850\,s, including model extraction, owner consent,
and durable session consumption. Verifier preparation takes a separate 39.208\,s.
The verifier rejects insufficient approvals, replay, and an exhausted challenge quota.

\subsection{Betting and Transcript Diagnostics}

The paired betting study uses 1,000 synthetic streams per family,
with four strategies applied to each stream: the adaptive rule and
fixed fractions 0.25, 0.495, and 0.5 of the maximal nonnegative bet.
Thus 4,000 streams produce 16,000 strategy trajectories.
The safe half-cap avoids the absorbing-zero behavior of a full boundary bet.
Adaptive/fixed-half-cap median stopping counts are 386/386,
237/237, 153/153, and 67/43 for TwinMark-, DeepSigns-, Uchida-, and
Adi-like streams.
These are synthetic score diagnostics, separate from the trained-model tests.

Figure~\ref{fig:betting} shows two recorded representatives selected by
distance to the family median or 95th-percentile stopping count, with ties
broken by seed and trial.
The TwinMark-like median saturates the cap.
The Adi-like 95th-percentile example changes its bets and stops at 99.
These examples illustrate how the strategies behave. The paired results in
Table~\ref{tab:stat} quantify their stopping performance.

\begin{figure*}[t]
\centering
\includegraphics[width=\textwidth]{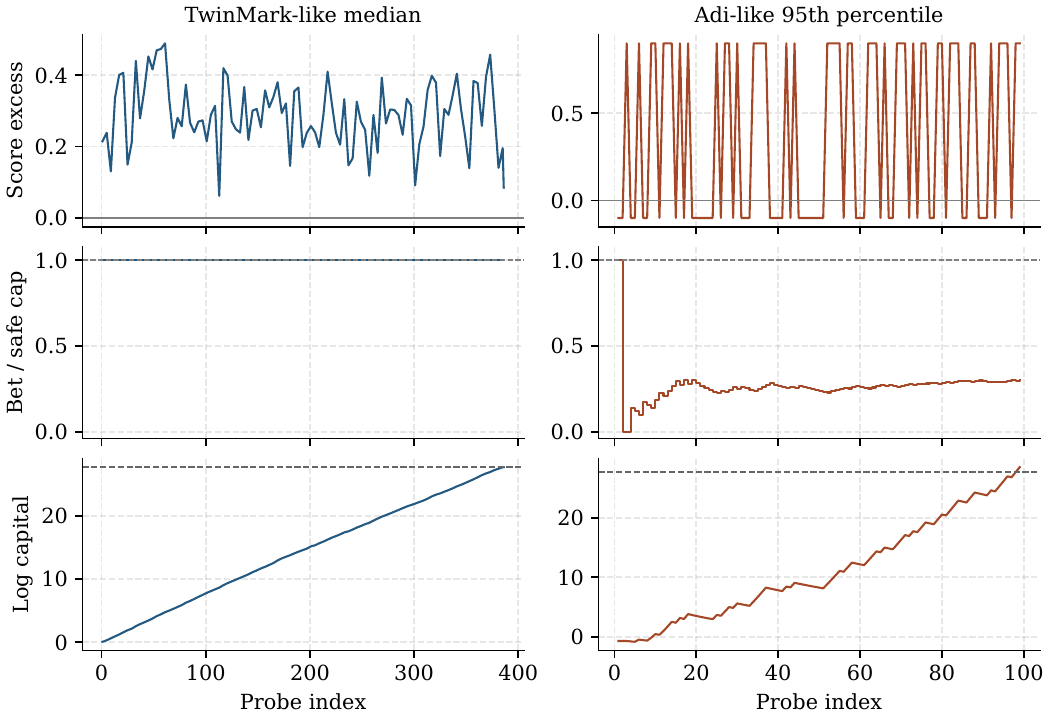}
\caption{Synthetic score, bet, and log-capital trajectories under the
safe half-cap policy. Left: TwinMark-like median representative.
Right: Adi-like 95th-percentile representative.
The dashed capital line is $\log(2^{40})$.
These diagnostics use represented real-valued factors and horizon 2,000,
rather than either complete integer circuit's horizon of 512.}
\label{fig:betting}
\end{figure*}

For transcript classifiers, two of ten zero-knowledge AUCs exceed 0.55
in their recorded orientation.
Using $\max(\mathrm{AUC},1-\mathrm{AUC})$ gives three zero-knowledge
and four function-hiding exceedances.
A formal privacy conclusion rests on Appendix~\ref{app:privacy}.
The AUC diagnostic requires matched public views and a statistical attack
analysis before it can establish an implementation leak.

\subsection{Artifact Checks}

Public re-verification checks six archived CFT proofs, five complete Groth16
proofs, all 72 native/common online proofs, and 24 conversion certificates.
The fresh authorized session separately verifies its CFT proof and two owner
signatures. The checks reject 11 altered feature vectors, 96 registration-point
substitutions, and one CFT proof splice. They also verify 512 custody openings.
The numerical and session tests cover floor division, norm endpoints, bet caps,
capital updates, first crossing, frozen padding, challenge budgets, and replay.

Each released measurement has a \texttt{run.json} record linking its
environment, input manifest, and exact measured source map.
Source-map prefixes are \texttt{9dfa50e568fe0c23} for complete CFT,
\texttt{4b1ea78134859a83} for Groth16, native/common, and authorized runs,
and \texttt{7c2b1496f7a22cd9} for custody.
The full hashes and source-file inventories are in \texttt{evidence/}.
The score-core sweep, calibration diagnostics, and standalone model-extraction
timings retain their separate recorded evidence. Appendix~\ref{app:environment}
describes the execution environment and commands.

\section{Source-Code Structure}
\label{label_appendix_source_code_structure}

The public implementation combines Rust proof systems with Python detector,
statistical, and session logic. Its structure is:

\begingroup
\small
\noindent\begin{minipage}{\columnwidth}
\begin{verbatim}
opal-zkp/
|-- crates/
|   |-- opal-cft/
|   |-- opal-groth16/
|   |-- opal-protocol/
|   `-- opal-python/
|-- src/opalzkp/
|-- evidence/
|-- docs/
|-- tests/
`-- vendor/bulletproofs-bls/
\end{verbatim}
\end{minipage}
\endgroup

\paragraph{Cryptographic implementation.}
\texttt{opal-cft} implements hidden polynomial evaluation, registration links,
shared commitments, arithmetic composition, and threshold custody.
\texttt{opal-groth16} implements the clipped projection relation, native and common detector
circuits, and conversion certificates.
\texttt{opal-protocol} defines shared protocol types and encodings.
\texttt{opal-python} exposes the Rust implementation through PyO3.

\paragraph{Statistical and protocol implementation.}
The Python package implements the four native mappings in \texttt{detectors/}
and the represented betting policies in \texttt{statistics/}.
\texttt{models/} authenticates models and reconstructs public observations.
\texttt{protocol/} coordinates registration, challenges, owner approvals,
verification, and durable attempt accounting.

\paragraph{Evaluation and reproducibility.}
\texttt{opal experiment} runs the complete proof, native comparison,
statistical, authorization, and custody workflows in \texttt{experiments/}.
\texttt{opal artifacts} verifies manifests and recomputes summaries.
\texttt{evidence/} contains public proof records, measured-source manifests,
and recorded diagnostics. Commands and timing boundaries are documented in
\texttt{docs/experiments.md}. Installation and session examples are in
\texttt{README.md} and \texttt{docs/commands.md}.
Regression tests are in \texttt{tests/}.

\paragraph{Environment specification.}
\label{app:environment}
The released proof measurements use an Intel Core i7-14700K workstation
with $28$ hardware threads and $64$\,GB of memory, running Arch Linux
kernel $7.2.7$. Cryptographic workloads use twelve Rayon workers.
The model pipeline uses an RTX 4090 and the recorded CUDA profile.
The release requires Rust $1.97.1$ (2021 edition) and uses
CPython $3.13.11$, NumPy $2.4.4$, PyTorch $2.12.0$, and torchvision $0.27.0$.
\texttt{Cargo.lock} and \texttt{uv.lock} pin dependencies.
Each workflow's \texttt{run.json} records its complete environment,
extension hash, and measured source identity.

\clearpage

\section*{Reproducibility Checklist}

\checksubsection{General Paper Structure}
\begin{itemize}

\question{Includes a conceptual outline and/or pseudocode description of AI methods introduced}{(yes/partial/no/NA)}
Yes. Figure 1 provides a conceptual overview of OPAL’s statistical layer, algebraic interface, and cryptographic layer. Section 4 and Section 4.1 describe the complete construction, including predicates P1–P8. Algorithm 1 in Appendix B specifies the end-to-end dispute protocol, Algorithm 2 in Appendix C specifies the functional-commitment construction, and Appendix F describes the KZG-mul-coeff inner-product protocol.

\question{Clearly delineates statements that are opinions, hypothesis, and speculation from objective facts and results}{(yes/no)}
Yes. Formal assumptions and scope restrictions are identified in Section 3.3; theoretical guarantees are separated into Proposition 1 and Theorems 1–3 in Section 4.2; empirical observations are reported in Sections 5.2–5.5, Figures 2–3, and Tables 1–2; and limitations and future-work statements are explicitly identified in Section 6.

\question{Provides well-marked pedagogical references for less-familiar readers to gain background necessary to replicate the paper}{(yes/no)}
Yes. Section 2 provides background and citations for white-box watermarking, zero-knowledge watermark verification, zkML, anytime-valid inference, functional commitments, KZG commitments, Bulletproofs, Fiat–Shamir, MPC, and trusted execution. Section 3.1 introduces the statistical and watermarking notation, while Appendix A provides a consolidated notation and abbreviation reference.

\end{itemize}
\checksubsection{Theoretical Contributions}
\begin{itemize}

\question{Does this paper make theoretical contributions?}{(yes/no)}
Yes. The paper introduces an anytime-valid zero-knowledge watermark-verification protocol, a rank-r function-hiding functional commitment, a bundled NIZK relation, and a threshold ownership extension. The principal guarantees are stated in Proposition 1 and Theorems 1–3 in Section 4.2, with supporting results in Appendices B–F.

	\ifyespoints{\vspace{1.2em}If yes, please address the following points:}
        \begin{itemize}
	
	\question{All assumptions and restrictions are stated clearly and formally}{(yes/partial/no)}
	Yes. Section 3.3 explicitly states assumptions A1–A4 and A3', including model access, calibration, adversarial behavior, and cryptographic setup. Cryptographic assumptions X1–X4 are introduced in Section 3.3 and formalized in Appendix C. Calibration assumptions are further specified in Appendix B.2, while threshold and setup assumptions are given in Appendix E.

	\question{All novel claims are stated formally (e.g., in theorem statements)}{(yes/partial/no)}
Yes. Proposition 1 and Theorems 1–3 state completeness, conditional statistical validity, extraction, and privacy. Appendices B, C, and E give supporting arguments. Runtime and setup comparisons are empirical observations with separate measurement boundaries.

	\question{Proofs of all novel claims are included}{(yes/partial/no)}
Yes. Appendices B–F provide the statistical, integer-enforcement, joint extraction and simulation, credential-composition, and coefficient-binding arguments. Appendix C gives the complete linked-proof simulator under the stated assumptions. The runtime comparison is measured evidence, not a theorem.

	\question{Proof sketches or intuitions are given for complex and/or novel results}{(yes/partial/no)}
	Yes. Sections 3.1 and Section 4.1 explain the intuition behind the e-process, predictable betting, adaptive stopping, in-circuit strategy replay, function-hiding commitment, coefficient-binding, and bundled proof construction. Figure 1 visually summarizes how the statistical and cryptographic components interact. Section 4.2 also explains the role of each theorem before the detailed proofs in Appendices B–F.

	\question{Appropriate citations to theoretical tools used are given}{(yes/partial/no)}
	Yes. The paper cites the theoretical foundations used throughout, including Ville’s inequality and e-processes in Sections 3.1 and 4.1, Pedersen and KZG commitments in Sections 3–4, CFT functional commitments in Section 4.1, Bulletproofs and compressed $\Sigma$-protocols in Section 4.1, Fiat–Shamir and the random-oracle model in Sections 3–4, and the actual-SRS, AGM, and random-oracle assumptions in Section 3.3 and Appendix C.

	\question{All theoretical claims are demonstrated empirically to hold}{(yes/partial/no/NA)}
Partial. Section 5 reports null diagnostics, paired stopping behavior, transcript classifiers, and component and complete-proof costs. Appendix G adds native-detector agreement and model utility. Formal guarantees rely on their proofs and assumptions. Classifier results and zero observed crossings do not certify cryptographic privacy or a population error rate.

	\question{All experimental code used to eliminate or disprove claims is included}{(yes/no/NA)}
	Yes. The supplementary material includes the complete code used for the statistical soundness study in Section 5.2 and Table 1, the leakage and distinguisher experiments in Section 5.3 and Figure 2, the operating-point comparison in Section 5.4 and Table 2, the dimension-scaling experiments in Section 5.5 and Figure 3, and the calibration and protocol experiments reported in Appendices B and F.
	
	\end{itemize}
\end{itemize}

\checksubsection{Dataset Usage}
\begin{itemize}

\question{Does this paper rely on one or more datasets?}{(yes/no)}
Yes. The empirical evaluation uses generated probe collections and score streams, collections of reference and held-out unwatermarked models for calibration, and a pretrained ResNet-18 artifact carrying the embedded key in the calibration experiment described in Appendix B.2. As stated there, the $K = 20$ reference instances and the $256$ held-out instances are independently seeded, randomly initialized ResNet-18 networks, unwatermarked by construction and used as untrained stand-ins for independently trained models; only the model under test is pretrained in that original diagnostic. The complete-protocol study adds three projection marks and 192 held-out variants on one ImageNet-pretrained checkpoint. The separate native comparison uses twelve keyed heads on a frozen encoder and all 10,000 CIFAR-10 test images (Appendix G).

\ifyespoints{If yes, please address the following points:}
\begin{itemize}

	\question{A motivation is given for why the experiments are conducted on the selected datasets}{(yes/partial/no/NA)}
	Yes. Section 5.1 motivates evaluating the four representative watermark paradigms -- Uchida, TwinMark, DeepSigns, and Adi -- and explains that reference unwatermarked models are required to calibrate the null mean. Section 3.3 and Appendix B.2 explain why the reference class must be task- and architecture-relevant. The supplementary material additionally documents the choice of ResNet-18, the probe collection, the synthetic streams, and the relationship of these artifacts to the paper’s statistical and cryptographic evaluation goals.

	\question{All novel datasets introduced in this paper are included in a data appendix}{(yes/partial/no/NA)}
	Not applicable. The paper does not introduce a standalone dataset intended as a scientific contribution. Experimental probes, score streams, reference models, and held-out models are generated evaluation artifacts. Their generators, configurations, and required artifacts are included in the supplementary material.

	\question{All novel datasets introduced in this paper will be made publicly available upon publication of the paper with a license that allows free usage for research purposes}{(yes/partial/no/NA)}
	Not applicable. No standalone novel dataset is introduced. The generated experimental artifacts, generation scripts, model identifiers, and configurations required to reproduce Sections 5.2–5.5, Figures 2–3, Tables 1–2, and Appendix B are included with the supplementary source release.

	\question{All datasets drawn from the existing literature (potentially including authors' own previously published work) are accompanied by appropriate citations}{(yes/no/NA)}
Partial. The watermark methods are cited in Sections 1–2. Appendix G identifies the official CIFAR-10 splits and torchvision ImageNet ResNet-18 V1 checkpoint by their resource names.

	\question{All datasets drawn from the existing literature (potentially including authors' own previously published work) are publicly available}{(yes/partial/no/NA)}
	Yes. All external datasets, model checkpoints, and evaluation artifacts used in the experiments are publicly accessible or included in the supplementary package. The supplementary documentation provides exact identifiers, versions, checksums, and retrieval or generation instructions corresponding to the experiments in Section 5 and Appendix B.2.

	\question{All datasets that are not publicly available are described in detail, with explanation why publicly available alternatives are not scientifically satisficing}{(yes/partial/no/NA)}
	Not applicable. No inaccessible third-party dataset is required. All generated artifacts are included or reproducible using the supplementary scripts, and all externally sourced artifacts are publicly available and identified in the supplementary documentation.

\end{itemize}
\end{itemize}

\checksubsection{Computational Experiments}
\begin{itemize}

\question{Does this paper include computational experiments?}{(yes/no)}
Yes. Sections 5.2–5.5 report computational experiments evaluating statistical soundness and stopping behavior, proof leakage, prover and verifier runtime, proof size, setup cost, and scaling with watermark dimension. The main results appear in Figures 2–3 and Tables 1–2, with additional experiments in Appendices B and F.

\ifyespoints{If yes, please address the following points:}
\begin{itemize}

	\question{This paper states the number and range of values tried per (hyper-) parameter during development of the paper, along with the criterion used for selecting the final parameter setting}{(yes/partial/no/NA)}
	Yes. Section~5.1 reports the main experimental sweep over $d \in \{16, 32, 64, 128, 256, 512, 1024\}$, the operating point $d = 128$ and $n = 80$, the stopping ceiling $n_{\max} = 2000$, the four watermark families, and the $128$-bit security target. Section~5.2 reports the statistical significance levels used for the null and power experiments. Appendix G records the training configurations and declared numerical profile of the native comparison. This is not a comprehensive search over all possible detector and backbone configurations.

	\question{Any code required for pre-processing data is included in the appendix}{(yes/partial/no)}
	Yes. The supplementary code appendix contains all preprocessing, model preparation, probe generation, score-stream generation, calibration, quantization, and serialization code required for the experiments in Sections 5.1–5.5 and Appendix B.2.

	\question{All source code required for conducting and analyzing the experiments is included in a code appendix}{(yes/partial/no)}
	Yes. The supplementary code appendix contains the OPAL implementation, baseline implementations or wrappers, experiment drivers, configuration files, calibration procedures, leakage-classifier code, statistical-analysis scripts, benchmark scripts, and scripts that reproduce Figures 2–3 and Tables 1–2, together with the additional results in Appendices B and F. The organization and purpose of these components are detailed in the \emph{Source-Code Structure} subsection in Appendix~\ref{label_appendix_source_code_structure}.

	\question{All source code required for conducting and analyzing the experiments will be made publicly available upon publication of the paper with a license that allows free usage for research purposes}{(yes/partial/no)}
    Yes. Upon publication, the complete supplementary code artifact will be released in a public repository under the dual MIT or Apache~2.0 license, both of which permit free use, modification, and redistribution for research purposes. The public release will include a versioned archival snapshot, identified by an immutable commit hash and release tag, corresponding to the code, configurations, and result-generation scripts used for the experiments reported in the paper.
        
	\question{All source code implementing new methods have comments detailing the implementation, with references to the paper where each step comes from}{(yes/partial/no)}
	Yes. The supplementary implementation is documented with references to figures, equations, algorithms, predicates, theorems, and the KZG-mul-coeff construction. The accompanying README maps each implementation module to the corresponding paper section, equation, algorithm, or predicate.

	\question{If an algorithm depends on randomness, then the method used for setting seeds is described in a way sufficient to allow replication of results}{(yes/partial/no/NA)}
	Yes. Section 5.1 states that experiments use ten fixed seeds, thirty warm repetitions per seed, and deterministic replay from a versioned snapshot. The supplementary material provides the exact master seed or seed list, seed-derivation method, random-number generators and versions, seed allocation across calibration and held-out models, and instructions for reproducing every seeded result in Sections 5.2–5.5, Figures 2–3, and Tables 1–2.

	\question{This paper specifies the computing infrastructure used for running experiments (hardware and software), including GPU/CPU models; amount of memory; operating system; names and versions of relevant software libraries and frameworks}{(yes/partial/no)}
	Yes. The \emph{Environment specification} in Appendix~\ref{app:environment} states the processor model and core topology, hardware-thread count, memory, operating system and kernel, core-pinning configuration, CPU cryptography and RTX 4090 model extraction, the Rust compiler and edition, and the versions of every cryptographic and scientific-computing library used, and Section 5.1 states the run protocol and points to it. The supplementary material additionally provides baseline versions and commit hashes and the exact benchmark commands used for Figure 3 and Table 2.

	\question{This paper formally describes evaluation metrics used and explains the motivation for choosing these metrics}{(yes/partial/no)}
	Yes. Section 5.2 defines false-positive rate, stopping time, acceptance rate, abort rate, median stopping time, and 95th-percentile stopping time in relation to Theorem 1 and Table 1. Section 5.3 defines AUC as a transcript diagnostic, including orientation reversal and reports it in Figure 2. Sections 5.4–5.5 motivate prover time, verifier time, proof size, setup time, and scaling with dimension as the relevant efficiency and trust-model axes, reported in Table 2 and Figure 3.

	\question{This paper states the number of algorithm runs used to compute each reported result}{(yes/no)}
Yes. Component timing uses ten seeds and 30 warm repeats. The synthetic null study has 100,000 trials, and the paired stopping study has 1,000 streams per family. Complete costs use five matched cases, with a sixth CFT authorization case reported separately. The native comparison has three keys per method, 36 model/key cases, 72 online proofs, and 24 conversion proofs.

	\question{Analysis of experiments goes beyond single-dimensional summaries of performance (e.g., average; median) to include measures of variation, confidence, or other distributional information}{(yes/no)}
Yes. Table 1 reports paired median and 95th-percentile stopping times. Figure 2 shows all seed-level AUCs and intervals for their means. Figure 3 includes interquartile ranges. Table 2 reports component means and standard deviations and labels complete costs separately. Appendix G provides native proof timing distributions.

	\question{The significance of any improvement or decrease in performance is judged using appropriate statistical tests (e.g., Wilcoxon signed-rank)}{(yes/partial/no)}
	Partial. Sections 5.2–5.5 use theoretical error bounds, repeated-run variation, medians, percentiles, interquartile ranges, standard deviations, and a pre-specified AUC leakage gate, as shown in Figures 2–3 and Tables 1–2. The paper does not presently report formal paired significance tests such as Wilcoxon signed-rank or permutation tests for the runtime or performance comparisons.

	\question{This paper lists all final (hyper-)parameters used for each model/algorithm in the paper’s experiments}{(yes/partial/no/NA)}
	Yes. Sections 3–5 and Appendix A report the principal final settings, including the security level, watermark dimension, rank, probe budget, stopping ceiling, statistical thresholds, calibration-class size, fixed-point precision, and betting constraints. The supplementary material provides a complete machine-readable configuration for every OPAL experiment, watermark family, baseline, leakage classifier, calibration study, and benchmark reported in Sections 5.2–5.5, Figures 2–3, Tables 1–2, and Appendices B and F.

\end{itemize}
\end{itemize}

\fi

\end{document}